\pdfoutput=1
\documentclass[11pt,a4paper]{article}
\usepackage[T1]{fontenc}
\usepackage{amsmath,amsthm,mathtools}
\usepackage{newpxtext,newpxmath}
\usepackage{microtype}
\usepackage[margin=29mm,top=26mm,bottom=27mm]{geometry}
\usepackage{booktabs,enumitem}
\usepackage{tikz}
\usetikzlibrary{arrows.meta}
\usepackage{xurl}
\usepackage[unicode,bookmarksopen,bookmarksdepth=2,pdfdisplaydoctitle,
  colorlinks,linkcolor=black,citecolor=blue!45!black,urlcolor=blue!45!black]{hyperref}
\usepackage{bookmark}
\hypersetup{pdftitle={The uncomputability of quantum capacity},
  pdfauthor={Mingkun Xiao},
  pdfsubject={Quantum information theory and computability},
  pdfkeywords={quantum capacity, coherent information, undecidability, finite actions}}

\newtheorem{theorem}{Theorem}
\newtheorem{lemma}[theorem]{Lemma}
\newtheorem{prop}[theorem]{Proposition}
\newtheorem{cor}[theorem]{Corollary}
\theoremstyle{definition}

\newcommand{\N}{\mathcal N}
\newcommand{\X}{\mathcal X}
\newcommand{\E}{\mathbb E}
\newcommand{\PP}{\mathbb P}
\newcommand{\one}{\mathbf 1}
\newcommand{\LL}{\mathcal L}
\newcommand{\BB}{\mathcal B}
\newcommand{\GG}{\mathcal G}
\newcommand{\Score}{\mathcal S}
\newcommand{\ket}[1]{\lvert #1\rangle}
\newcommand{\bra}[1]{\langle #1\rvert}
\DeclareMathOperator{\tr}{Tr}
\DeclareMathOperator{\Cov}{Cov}
\DeclareMathOperator{\off}{off}
\DeclareMathOperator{\id}{id}
\newcommand{\ba}{\boldsymbol a}
\newcommand{\bc}{\boldsymbol b}
\newcommand{\bx}{\boldsymbol x}
\newcommand{\br}{\boldsymbol r}
\newcommand{\bl}{\boldsymbol l}
\newcommand{\T}{^{\mathsf T}}
\newcommand{\point}[1]{\par\smallskip\noindent\textbf{#1.}\enspace}
\setlist{leftmargin=*,itemsep=.3ex,parsep=0pt,topsep=.7ex}
\title{\bfseries The uncomputability of quantum capacity}
\author{Mingkun Xiao\thanks{Email: \texttt{1230604016@cnu.edu.cn}}}
\date{12 December 2026}

\begin{document}
\maketitle
\begin{abstract}
We prove that the unassisted quantum capacity of a finite-dimensional
memoryless channel is uncomputable as a function of its Choi matrix.
Even an additive error of one qubit per use is impossible to guarantee
uniformly on positive definite Choi matrices with rational real and
imaginary parts. The dimensions are part of the input.
We reduce the halting problem to tests of fixed points of words in
finite permutations, and then encode such tests in the entropy difference
of two classical-input quantum channels. Near-optimality forces a common
permutation for each generator. We recover the permutations by varying
the density of sampled outputs, using the fourth-order term in the binary
entropy to rule out repeated matches. Finally, we realize the entropy
difference as coherent information up to a known additive shift and a
uniformly small error at every blocklength. The upper bound holds for
arbitrary entangled inputs.
\end{abstract}

\section{Introduction}\label{sec:statement}

Can the quantum capacity of a memoryless channel be computed from a
finite description of the channel? For each fixed blocklength,
the maximum coherent information is a computable finite-dimensional
optimization problem. Taking the best value up to a given blocklength gives a
nondecreasing sequence of lower bounds on quantum capacity. The difficulty is to tell when
the best bound obtained so far is close to the limit. We show that in
general even a coarse estimate of that limit would decide the halting
problem.

Let $\N\colon\mathcal L(A)\to\mathcal L(B)$ be a completely positive
trace-preserving map between finite-dimensional systems. We use the
ordinary quantum capacity $Q(\N)$ in qubits per channel use. The encoder
and decoder may act jointly on arbitrarily many systems. Each use of
the channel is independent, the transmission error tends to zero,
and there is no shared entanglement, side communication or feedback.
We specify $\N$ by its dimensions and its unnormalized Choi
matrix~\cite{Choi}
\[
 J_{\N}=\sum_{i,j}\ket i\bra j\otimes\N(\ket i\bra j),
 \qquad J_\N\succeq0,\qquad \tr_B J_\N=I_A .
\]
Each real and imaginary part of an algebraic entry can be encoded by
an integer polynomial and a rational isolating interval.
We use the standard effective arithmetic and order tests for real
algebraic numbers~\cite[Chap.~10]{BPR}.

\begin{theorem}\label{thm:main}
No algorithm, given a finite-dimensional channel with algebraic Choi
matrix and a rational $\epsilon>0$, always halts with a rational $q$
satisfying $|q-Q(\N)|\le\epsilon$.
This remains true for $\epsilon=1$ and $J_\N\succ0$ over
$\mathbb Q(\mathrm i)$, with the dimensions allowed to vary.
\end{theorem}

Write $S$ for von Neumann entropy, $H$ for Shannon entropy, and $h$
for binary entropy. We take logarithms to base two and write $\ln$
for the natural logarithm. Let $\N^c$ denote the complementary channel
in a Stinespring dilation of $\N$~\cite{Stinespring}. The
Lloyd--Shor--Devetak coding theorem~\cite{Lloyd,Shor,Devetak} gives
\begin{equation}\label{eq:capacity}
 \begin{split}
 a_n(\N)&=\max_\omega\big[S(\N^{\otimes n}(\omega))
              -S((\N^c)^{\otimes n}(\omega))\big],\\
 Q(\N)&=\sup_{n\ge1}\frac{a_n(\N)}n .
 \end{split}
\end{equation}
The optimized quantity is the coherent information introduced by
Schumacher and Nielsen~\cite{SN}. The maximum ranges over all density
operators on $A^{\otimes n}$. Product inputs give superadditivity of
$a_n$, so the supremum in \eqref{eq:capacity} is also a limit.
We use Devetak's formulation~\cite[Proposition~7, Eq.~(53)]{Devetak}. It covers both entanglement transmission and
subspace transmission, whose equivalence was established by Barnum,
Knill and Nielsen~\cite{BKN}. See also \cite{BNS} for the coherent
information converse and \cite{HHWY} for a decoupling proof of
achievability.

\subsection{Prior work}

\point{Regularization}
Joint coding across several uses can improve the rate.
DiVincenzo, Shor and Smolin~\cite{DSS} exhibited degenerate codes
that beat the hashing rate on a depolarizing channel. Leditzky, Leung
and Smith~\cite{LLS} showed superadditivity of coherent information
for the dephrasure channel. Even the tensor product of two different
zero-capacity channels can have positive quantum capacity, as shown
by Smith and Yard~\cite{SY}.

Cubitt et al.~\cite{Cubitt} proved that for every $m$ there is a channel
with $a_m=0$ and $Q>0$. The channel in this statement varies with $m$.
Wu and Wang~\cite[Remark~V.7]{WW} discuss the distinction between
such examples and finite attainment for one channel. For numerical
approximation, an algorithm could choose a blocklength as a function of
both the channel and the desired accuracy. Corollary~\ref{cor:cutoff}
rules out even this choice at a fixed accuracy.

\point{Effective bounds}
Boche, B\"ock and Deppe~\cite[Theorem~21 and Corollary~22]{BBD}
showed that a computable superadditive sequence may have a
noncomputable normalized limit. The question for \eqref{eq:capacity}
is how much the tensor powers of a single channel restrict the
sequence. Approximate degradability~\cite{SSWR} and semidefinite
converse bounds~\cite{WFD} give computable upper estimates.
If a uniform sequence of computable upper estimates converged to
$Q$ for every channel, one could run it alongside the lower bounds
in \eqref{eq:capacity} and stop as soon as the gap certified the
requested accuracy.

\point{Undecidability}
Wolf, Cubitt and P\'erez-Garc\'ia~\cite{WCP} studied decidability
questions for quantum channels. Wilde~\cite[Sec.~26.6]{Wilde}
discussed the difficulty of finite formulas for regularized
capacities. Elkouss and P\'erez-Garc\'ia~\cite{EPG} proved
uncomputability for communication channels with memory.
For memoryless quantum channels, Bhattacharyya, Mehta and
Zhao~\cite[Theorems~1.1 and~1.2]{BMZ} proved QMA-hardness of
approximating $Q$ on circuit inputs and undecidability for a
restricted entanglement-assisted one-shot zero-error classical task.

A pair of manuscripts proposes an undecidability result for complete
information comparisons~\cite{Order} and a reduction from this
comparison problem to deciding whether $Q=0$~\cite{Zero}.
An exact zero test and an additive approximation have different
computability requirements~\cite[p.~2, footnote~2]{WCP}. In particular,
approximations at successively finer precisions can certify a strict
positive value without ever certifying zero. Our reduction produces
two separated rational thresholds, and the lower-capacity case
can have positive capacity.

\subsection{Idea of the proof}

Our starting point is a decision problem about finite permutations.
Given a list of words in generators and their inverses, a test asks
which words fix a uniformly chosen point. There is no bound on the size
of the set on which the permutations act. We use the subgroup tests
of Bowen, Chapman, Lubotzky and Vidick~\cite{BCLV} and the tailored
games of Bowen, Chapman and Vidick~\cite{BCV}. These arose in the
resolution of the finite approximation problem for unimodular random
networks posed by Aldous and Lyons~\cite[Question~10.1]{AL}.

The main difficulty is to make a memoryless channel test a structure
of unknown size. We let the blocklength supply the vertices of a
finite action. Each input letter proposes local data at a fixed number
of vertices. It specifies the colors that should appear at the ends
of paths, but contains no addresses pointing to other letters. Correlations
among the input letters supply the edges. The proof must recover those
edges from any input with a sufficiently large coherent information.

We separate this task into two problems. First we construct two families
of quantum states indexed by the same classical alphabet. Their entropy
difference rewards the ability to predict a row of random bits from
random subsets of a second row. Near equality in an information bound
forces accurate prediction at a continuum of sampling densities.
Differentiating the resulting finite polynomials reveals a matching of
bits, and a fourth-order entropy estimate makes the matching almost
bijective. Noisy public flags then enforce agreement of the local data
along the matched edges. One permutation per generator must account for
all occurrences of that generator in the test.

Second, we realize the entropy difference by a single channel. Its
input includes a quantum register for the letter, so a converse for
classical distributions alone would be insufficient. A controlled
random unitary and a measurement on the remaining purification give a
bound uniform over all entangled inputs. Both steps have errors controlled
per use, independently of the size of the action.

Sections~\ref{sec:source}--\ref{sec:bounds} give the reduction and the
input associated with a perfect action. Sections~\ref{sec:density}--\ref{sec:action}
prove the converse for the two signal families. Section~\ref{sec:params}
derives the capacity gap using the realization theorem proved in
Section~\ref{sec:compiler}. Section~\ref{sec:rational} finishes the proof
and identifies the computability class of the strict threshold problem.

\section{Finite permutation tests}\label{sec:source}

Fix $d$ generators. A finite action assigns a permutation $\pi_s$ of
a common nonempty finite set $\mathcal V$ to every generator $s$.
Set $\pi_{s^{-1}}=\pi_s^{-1}$, $\pi_\emptyset=\id$ and
$\pi_{ws}=\pi_w\circ\pi_s$. Thus the rightmost letter acts first.
A test consists of words $w_1,\ldots,w_L$ and a finite rational
distribution $\mu$ on Boolean functions of $L$ bits. Its rejection
probability on the action $\pi$ is
\[
 \operatorname{rej}(\pi)=
 \mathop{\mathbb P}_{D\sim\mu,\,v\sim\mathrm{Unif}(\mathcal V)}
 \left[D\!\left((\one_{\{\pi_{w_i}(v)=v\}})_{i=1}^L\right)=0\right],
\]
with the challenge $D$ independent of the root $v$. A perfect action
has rejection zero, equivalently every positive-weight challenge passes
at every root. We merge repeated queries, substitute true for the empty
word, and omit zero-weight challenges. Write $D_w=\sum_i |w_i|$.

\begin{prop}[Finite-action gap]\label{prop:hard}
There is a computable map taking a program $e$ to a finite permutation
test and a positive rational $g_e$. If $e$ halts on empty input, the
test has a perfect finite action. Otherwise every finite action has
rejection probability at least $g_e$.
\end{prop}

The equality $\mathrm{MIP}^*=\mathrm{RE}$ of Ji, Natarajan, Vidick,
Wright and Yuen~\cite{JNVWY} relates halting to the values of
nonlocal games. The additional structure we need is that a halting
instance admits a perfect strategy by signed permutations. The
finite-action gap follows from the subgroup-test reduction
\cite[Definition~7.1 and Theorems~7.3--7.4]{BCLV} and the halting
reduction to tailored games \cite[Theorem~2.31]{BCV}. Indeed, membership
of a word in the stabilizer of a point is precisely the corresponding
fixed-point query. In the halting case the signed permutations are
$Z$-aligned and commute along edges. These are precisely the hypotheses
used in \cite[Theorem~7.3(1)]{BCLV} to obtain a perfect finite action. In the nonhalting
case the synchronous value of the game is at most $1/2$.
For maximum answer length $\Lambda>0$, the soundness estimate
of \cite[Theorem~7.3]{BCLV} takes an action of rejection $\eta$ to a
strategy of value at least $1-C\Lambda^4 2^{6\Lambda}\eta$, for a
universal constant $C$. Thus any fixed integer $C_0\ge\max(1,C)$
gives the computable choice $g_e=(2C_0\Lambda^4 2^{6\Lambda})^{-1}$.
If $\Lambda=0$, the value of the game is computed from the unique
empty answers.

Appendix~\ref{sec:explicit-source} gives an alternative construction
with no unspecified constant. It uses a single Boolean function on
a larger list of words and permits $g_e=1/2$.

The following conversion is the main step of the proof.

\begin{theorem}[Capacity gap]\label{thm:gap}
Given a finite permutation test and a rational $g\in(0,1]$, one can
compute a memoryless channel $\N$ with algebraic Choi matrix and two
rational numbers $l<h_*$ with $h_*-l>8$ such that
\begin{align*}
 \exists\,\pi\quad\operatorname{rej}(\pi)=0
 &\quad\Longrightarrow\quad
       \exists\,n\ge1\quad a_n(\N)/n\ge h_*,\\
 \forall\,\pi\quad\operatorname{rej}(\pi)\ge g
 &\quad\Longrightarrow\quad
       \forall\,n\ge1\quad a_n(\N)/n\le l .
\end{align*}
All parameters of the channel and the thresholds depend only on the
test and $g$.
\end{theorem}

The two implications have different blocklength quantifiers. A perfect
action on $m_0$ points will give an input at length $m_0$. In the other
direction a single violation of the upper bound, at any length, will
give an action with rejection below $g$. In particular the low side
may have positive quantum capacity.

For $d=0$ or $L=0$, the challenge answers are constant. Use a $16$-qubit
identity channel if all challenges pass, and a replacement channel
otherwise, with thresholds $2$ and $14$. We assume $d,L\ge1$ below.

\section{An entropy difference on a classical alphabet}\label{sec:signals}

Consider two families of algebraic density matrices
$(\xi_x)_{x\in\X}$ and $(\zeta_x)_{x\in\X}$ on fixed, possibly different
spaces. We call the corresponding output systems Bob and Eve. Given any
distribution $p$ on $\X^n$, put
\begin{equation}\label{eq:objective}
 f_n(p)=S\!\left(\sum_{\bx}p_{\bx}\bigotimes_i\xi_{x_i}\right)
       -S\!\left(\sum_{\bx}p_{\bx}\bigotimes_i\zeta_{x_i}\right).
\end{equation}
We may specify the two families independently. The following proposition,
proved in Section~\ref{sec:compiler}, connects their entropy difference to
one ordinary channel. It lets us work with classical distributions
until the final realization step.

\begin{prop}[Uniform realization]\label{prop:compiler}
Given the families and any rational $\epsilon>0$, one can compute a single ordinary
quantum channel with algebraic Choi matrix and a known integer $b'$ such that
\begin{equation}\label{eq:compiler}
 \left|\frac{a_n(\N)}{n}-b'-\frac{\max_p f_n(p)}{n}\right|\le\epsilon
                   \qquad\text{for every } n\ge1 .
\end{equation}
More precisely, for every $n$-use input $\omega$ to this channel,
\[
 I_c(\omega,\N^{\otimes n})\le f_n(p_\omega)+n(b'+\epsilon),
\]
where $I_c$ denotes the entropy difference inside the maximum in
\eqref{eq:capacity} and $p_\omega$ is the diagonal distribution of a
specified input register. Conversely, each distribution $p$ gives an
input with coherent information at least $f_n(p)+n(b'-\epsilon)$.
\end{prop}

\point{Why quantum outputs matter}
If the states within each family commute, diagonalizing them gives two classical
channels with outputs $B,E$. Couple the outputs independently given
the input. Following the telescoping argument of Csisz\'ar and
K\"orner~\cite{CK}, replace the $E$ outputs by $B$ outputs one at a time.
Then \eqref{eq:objective} equals
\[
 \sum_i\big[H(B_i\mid B_{<i},E_{>i})-H(E_i\mid B_{<i},E_{>i})\big].
\]
Conditioning on any value of the outside outputs simply changes the input
distribution at position $i$. Hence $\max f_n=n\max f_1$. Our construction uses
noncommuting qubits at two different scales.
The mutual information of a matched pair will be close to a prescribed
fraction of the entropy of the weaker signal, even when both entropies
are small. See \eqref{eq:pair}. Related nonadditivity phenomena for classical-input
wiretap channels involve an additional optimization over message
preprocessing \cite{TBR,HS}. Here the only variable in
\eqref{eq:objective} is the joint input law.

\subsection{Local data and edge labels}\label{sec:tables}

Choose an integer $k\ge1$ such that $L2^{-k}<g/8$. Write $[m]=\{1,\ldots,m\}$.
At a single vertex $v$ we allow the following data.
\begin{itemize}
\item For every tested word and every prefix $w$ of such a word there is a color
$C_{w,v}\in\{0,1\}^k\times[2L+1]$. The root color is $C_{\emptyset,v}=(K_v,c_v)$.
We call $K_v$ the root identifier.
\item For each generator $s$ there is a row bit $X_{v,s}$ and a column bit
$Y_{v,s}$, written as signs in $\{-1,1\}$.
\end{itemize}
Restrict the alphabet by requiring all positive-weight challenges to pass at the
letter when the answers are computed as $\one_{\{C_{w,v}=C_{\emptyset,v}\}}$. This
is a finite support condition. If no letter survives, the perfect case is
impossible by the coloring argument in Section~\ref{sec:perfect}. In that case
output the replacement channel with the same thresholds as in
Section~\ref{sec:source}.

\point{Tables}
Each row and column has a table beginning with its generator label $s$. List, in
the same order at both ends, every prefix extension using $s$ or $s^{-1}$. The
entries at vertex $v$ are
\begin{center}
\begin{tabular}{@{}lcc@{}}
\toprule
Extension & row table & column table\\
\midrule
$w\longrightarrow ws$ & $C_{ws,v}$ & $C_{w,v}$\\
$w\longrightarrow ws^{-1}$ & $C_{w,v}$ & $C_{ws^{-1},v}$\\
\bottomrule
\end{tabular}
\end{center}
Equality of the row table at $v$ and the column table at $v'=\pi_s(v)$ verifies
\emph{all} occurrences of that generator on this edge. For example, a negative
extension then gives $C_{ws^{-1},v'}=C_{w,v}$. The same slot is used wherever this
prefix occurs.

\point{Rational representatives}
Enumerate all possible tables, including the generator index, by
$j=1,\ldots,C_{\rm tab}$. For table $j$ use the four rational numbers
\[
 \tfrac12\pm a_j^{\circ},\quad \tfrac12\pm b_j^{\circ},
 \qquad a_j^{\circ}=\frac{j}{4(C_{\rm tab}+1)},\qquad
 b_j^{\circ}=a_j^{\circ}+\tfrac14 .
\]
The four-element sets are disjoint. For the construction of a perfect
input we will draw a representative by taking the smaller radius with
probability
$((b_j^{\circ})^2-1/16)/((b_j^{\circ})^2-(a_j^{\circ})^2)$
and the larger one otherwise, then choosing the sign fairly. Its mean
is $1/2$ and its second moment is $5/16$ for every table. Each endpoint includes in
its letter \emph{any} one of the four representatives of its table, denoted by
$u_i$ on a row or $v_i$ on a column. Here $i$ indexes a vertex and generator. All
distinct representatives differ by at least
$\Delta=1/[4(C_{\rm tab}+1)]$. The choice of a representative is part
of the alphabet. In the converse its distribution is arbitrary.

\point{Packing}
A letter $x\in\X$ consists of the data and representatives for $H$
vertices, with no constraints between them. The integer $H$ will be chosen from the
test and $g$ alone. A block of $n$ uses contains $m=nH$ vertices and $N=md$
row-column index pairs. We allow an arbitrary law on these blocks. We use $X,Y$ for
the vectors of $N$ row and column bits and $K$
for the vector of $m$ root identifiers. An index $i$ denotes a pair
$(v,s)$ of a vertex and a generator. We reserve $\N$ for the channel
and $H(\cdot)$ for Shannon entropy.

\subsection{Flags and erasures}
Set
\[
 \alpha=1/16,\qquad r_-=1/3,\qquad r_+=2/3,\qquad
 d_r=r_+-r_-,\qquad v_*=(r_-+r_+)/2 .
\]
For integers $j\ge64$ and $\ell\ge2$ to be fixed in Section~\ref{sec:params}, set
\[
 \gamma=2^{-32j},\qquad \beta=\gamma^{2+1/32},\qquad B_*=\beta\gamma^2,
 \qquad u=\gamma^{12},\quad t=u^\ell,\quad \tau=t^2 .
\]
Given the input, draw mutually independent binary flags with parameters
\[
 a_i=\PP(A_i=1\mid\text{input})=\tfrac12+\alpha u_i,\qquad
 b_i=\PP(R_i=1\mid\text{input})=\tfrac12+\alpha v_i .
\]
Write $F=(A,R)$, $w_i=1+\beta A_i$, $r_i=r_-+d_r R_i$ and
$\bar r_i=\E[r_i\mid\text{input}]=v_*+\alpha d_r v_i$.
Given $F$, independently include row $i$ in a set $\Omega$ with probability $\tau
w_i$ and column $i$ in $J$ with probability $r_i$. All these draws are
conditionally independent. Both outputs contain classical records of $F,\Omega,J$.
The two records have the same distribution, so their Shannon entropies
cancel in \eqref{eq:objective}. We use a common probability space for
calculating the two marginal entropies.

\subsection{Weak signals}
For $x=\pm1$ let
\[
 \ket{Q_t(x)}=\sqrt{1-t}\ket{0}+x\sqrt t\ket{1}.
\]
We also write $Q_t(x)$ for the pure state. Independently of all other data, take
independent signs $B_i$ of mean $\gamma$, and write $V_i=Y_i B_i$. Sending
$Q_u(V_i)$ and averaging over the noise, given $Y_i=y$, means preparing the state
\[
            \rho_y=\begin{pmatrix}1-u&\gamma y\sqrt{u(1-u)}\\
                        \gamma y\sqrt{u(1-u)}&u\end{pmatrix}.
\]
Both receivers see only the indicated quantum signals, averaged over
the noise. The variables $V_i$ will be useful for bounding their entropies.
\begin{itemize}
\item Bob receives $Q_u(V_i)$ for all columns, the root identifiers $K$ and one
fixed binary linear hash of the $Hd$ row bits in each letter. Its length is
$a=\lfloor(1-\gamma^6)Hd\rfloor$. Section~\ref{sec:hash} constructs the hash.
\item Eve receives $Q_u(V_j)$ for $j\in J$ and $Q_t(X_i)$ for $i\in\Omega$. Missing
signals are replaced by fixed pure states.
\end{itemize}
In both families the flags are local to one letter. Conditional on a
classical input string, the signals at different uses form a product.

\subsection{An entropy identity}
Write $h_u=h(u)$ and $h_t=h(t)$. For fixed $F=f$ and fixed masks, take the
entropies of the states averaged over the actual conditional input law. Define
\begin{equation}\label{eq:loss}
 \begin{split}
 D_f(J)&=\E_\Omega\!\left[|\Omega|h_t+|J|h_u-
     S(Q_t(X_\Omega)Q_u(V_J)\mid F=f)\right],\\
 D_f^Y&=Nh_u-S(Q_u(V)\mid F=f),\qquad
 L_f(J)=\frac{D_f(J)-D_f^Y}{\tau h_t}.
 \end{split}
\end{equation}
The expectation over $\Omega$ is conditional on $f$. Put $\LL(z)=\E L_F(J)$ when
$J$ is chosen independently by coordinate with probabilities $z_i$ given $F$. Thus
$z$ is a function of $F$ with values in $[0,1]^N$, and
$\LL$ averages first over the mask conditional on the flags, then
over the flags. We use $r$ for the actual vector and a scalar $q$ for a uniform
vector. Without the identifiers and hashes, \eqref{eq:objective} is exactly
\begin{equation}\label{eq:bare}
        \E\left[(N-|J|)h_u-\tau h_t\sum_i w_i\right]+\tau h_t\LL(r).
\end{equation}
Let $\BB$ be the conditional entropy of the identifiers and hashes given the rest
of Bob's output. Define
\[
 P_i=\frac{v_*}{2}+\alpha v_* u_i+\frac{\alpha d_r}{2}v_i+
                       \frac{\alpha^2 d_r}{2}(u_i^2+v_i^2).
\]
Define the score by subtracting the expectation in \eqref{eq:bare}
and a further term linear in the input law. This gives
\begin{equation}\label{eq:score}
 \Score=\BB+\tau h_t\left[\LL(r)-\gamma^2\E\sum_i(\bar r_i+\beta P_i)\right].
\end{equation}
All adjustments are expectations of explicitly computable functions of individual
letters. We realize them in Section~\ref{sec:params} without making the
representatives public.

\point{The purpose of the quadratic term} For a fixed row $i$ and column $j$, the
conditional mean of
$A_i r_j$ given the input is $a_i\bar r_j$. Its bilinear term is $\alpha^2d_r u_i v_j$.
Replacing this term by $\alpha^2d_r(u_i^2+v_j^2)/2$ subtracts a
multiple of $(u_i-v_j)^2$ from the net reward. Summing over a
permutation removes its influence on all terms except the mismatch
penalty. Section~\ref{sec:bias} treats the dependence of the permutation
on the flags.

\section{Bounds on the signal score}\label{sec:bounds}

The upper and lower bounds use the same normalization. A classical
prediction with squared bias $\gamma^2$ can account for at most
$\gamma^2 h_t$ of the entropy deficit of a row qubit. A matched pair
of weak signals attains this amount up to a relative error that vanishes
as $\ell$ grows.

\subsection{A prediction bound for arbitrary input laws}\label{sec:prediction}

Define $d_2(x)=1-h((1-x)/2)$, $\lambda=\ln 2$ and $C=d_2(\gamma)$. The even series
of the binary entropy deficit gives, for $|x|\le1$ and the small $\gamma$ above,
\begin{equation}\label{eq:series}
 \begin{split}
 d_2(x)&=\frac{1}{\lambda}\sum_{v\ge1}\frac{x^{2v}}{2v(2v-1)},\\
 \gamma^2+\frac{\gamma^4}6&\le 2\lambda C\le
 \gamma^2+\frac{\gamma^4}6+2\gamma^6\le\gamma^2+\gamma^4 .
 \end{split}
\end{equation}

\begin{lemma}[One bit]\label{lem:one}
Let $X$ be a classical sign and let a quantum register $R$ be prepared from a
classical variable $D$, conditionally independently of $X$. Then
\begin{equation}\label{eq:onebit}
                  h_t-S(Q_t(X)\mid R)\le h_t\,\E\big[\E[X\mid D]^2\big].
\end{equation}
\end{lemma}
\begin{proof}
The preparation map from $D$ to $R$ can only decrease mutual
information with $Q_t(X)$ by data processing~\cite{Lindblad}.
Thus $S(Q_t(X)\mid R)\ge S(Q_t(X)\mid D)$. For a fixed value of
$D$ let $x$ be the conditional mean of $X$. The eigenvalues of the averaged qubit state
show that the entropy deficit is
\[
 d_2\!\left(\sqrt{(1-2t)^2+4t(1-t)x^2}\right)-d_2(1-2t).
\]
This is convex as a function of $x^2$ by \eqref{eq:series}. Its endpoint values are
$0$ and $h_t$, so its chord gives the desired bound.
\end{proof}

In \eqref{eq:loss} the deficit of $Q_u(V_J)$ alone is at most $D_f^Y$. Indeed, each
extra signal adds conditional entropy at most $h_u$. Expand the remaining
conditional entropy by the chain rule over the active row bits in any fixed order.
In an active term $i$ the conditioning register can be prepared from $V_J$ and the
other active raw $X$ bits. By Lemma~\ref{lem:one} we can reveal these classical
variables and add further raw bits.

\point{One common auxiliary record}
Introduce a Bernoulli mask $U$ of density $2\tau$, independent of the
input, flags and noise, and put $F'=(F,U,X_U)$. Fix $F=f$ and $J$.
The term for row $i$ in the chain rule has a factor
$\PP(i\in\Omega\mid F=f)=\tau w_i(f)$. Conditional on this activation
the remaining inclusion coins retain their original law. Since
$\tau w_j\le2\tau$, using one uniform random number per coordinate
couples $\Omega\setminus\{i\}$ to a subset of $U\setminus\{i\}$.
Include $i$ in $U$ by an independent coin of probability $2\tau$.

The extra conditioning increases the mean square of a conditional
expectation. Given $f,J,U$, the remaining mask choices convey no
information about the input. Consequently
\[
 L_f(J)\le\sum_i w_i(f)\,
   \E\!\left[\E[X_i\mid F',J,V_J]^2\mid F=f,J\right].
\]
We can now average over the original law of $(F,J)$. The factor
$w_i(f)$ stays inside the average, and the reference law of
$(F',J,V_J)$ is common to all $i$. Keeping $X_U$ in that record
allows for the possibility that a few revealed bits resolve a global
sign ambiguity.

For any column mask $J$ chosen given $F$ independently of all remaining data,
define $m_i(J)=\E[X_i\mid F',J,V_J]$, $M_J=\sum_i\E m_i(J)^2$. The preceding
argument gives
\begin{equation}\label{eq:prediction}
     \E L_F(J)\le\sum_i\E[w_i m_i(J)^2]\le(1+\beta)M_J .
\end{equation}
This estimate also holds for masks whose entries are dependent given $F$. The
auxiliary mask $U$ is used only in the proof.

Write $\delta_X=1-H(X\mid F')/N$ and $l_J=\E |J|/N$. We have the information budget
\begin{equation}\label{eq:budget}
 \begin{split}
 \sum_i \E d_2(m_i(J))
  &\le N-H(X\mid F',J,V_J)\\
  &\le \delta_X N+C\E |J|-\big[\E |J|-H(V_J\mid F',J)\big].
 \end{split}
\end{equation}
The first inequality is subadditivity. In the second, $J$ itself gives no
additional information about $X$ given $F'$, and $H(V_J\mid X,F',J)\ge(1-C)\E|J|$
by conditioning further on $Y$. At full density the last bracket measures the
deficit of $V$ from the uniform law given $F'$.

\subsection{The input associated with a perfect action}\label{sec:perfect}

Suppose a perfect action has $m_0$ vertices. Take $H$ disjoint copies and pack them
into $n=m_0$ letters. Choose all $K_v$ independently and uniformly. Join $v$ to
$\pi_w(v)$ by an undirected edge whenever $w$ is tested
and $\pi_w(v)\ne v$. The maximum degree is at most $2L$, so a deterministic greedy
coloring $c_v$ with $2L+1$ colors suffices. Set $C_{w,v}=C_{\emptyset,\pi_w(v)}$
for all prefixes. This ensures that every proposed answer is correct, regardless of
the $K_v$.

Let $\pi$ send the row $(v,s)$ to the column $(\pi_s(v),s)$. Matched tables
coincide. Independently for each matched row-column pair, including loops and
parallel edges, sample one common representative for both endpoints as in
Section~\ref{sec:tables}. Draw the $X_i$ independently and fairly, independently of
all preceding data, and set $Y_{\pi(i)}=X_i$.

Given the common representative, the two flags $A_i,R_{\pi(i)}$
are independent with the same success probability. Their joint law
after averaging the representative thus depends only on its first two
moments. These are common to all tables. The conditional law of $F$
given $K$ is a product over the fixed matching with factors independent
of $K$. The row bits are independent of both. Hence the entropy gain
from the identifiers is $mk$, and the weak signals factor over matched
pairs conditional on $F$ and the masks. The sender can prepare this
joint input law locally.

\subsection{Mutual information of a matched pair}

For a fair sign $X$ and $V=XB$ with an independent sign $B$ of mean $\gamma$, we claim
\begin{equation}\label{eq:pair}
 I(Q_t(X):Q_u(V))\ge\gamma^2 h_t(1-e_\ell),\qquad
 e_\ell=\frac{1+\ln(1/u)+2t}{\ln(1/t)} .
\end{equation}
Both marginals are diagonal. The joint state splits into two blocks with diagonals
$((1-t)(1-u),tu)$ and $((1-t)u,t(1-u))$. Both off-diagonals are
$z=\gamma\sqrt{t(1-t)u(1-u)}$. For a block with fixed diagonal $a,b>0$ the
derivative of its entropy deficit in natural units with respect to $z^2$ is
\[
                \frac{\ln(\lambda_+/\lambda_-)}{\lambda_+-\lambda_-},
\]
where $\lambda_\pm$ are the eigenvalues. It is nondecreasing, since
$\operatorname{artanh}(x)/x$ is nondecreasing on $(0,1)$. At $z=0$ the joint state
is the product of the marginals. Using the derivative at zero and $p_0=1-u$,
$p_1=u$, the mutual information in natural units is at least
\[
 \gamma^2 u(1-u)t(1-t)
        \sum_{i\ne j}\frac{\ln((1-t)p_i/(tp_j))}{(1-t)p_i-tp_j}.
\]
In this sum $i,j\in\{0,1\}$. Since $t<u<1/2$, the denominators are positive.
Replacing them by $(1-t)p_i$ gives a lower bound. Each logarithm is at least
$\ln(1/t)-\ln(1/u)-2t$. Since $u(1-u)\sum_i 1/p_i=1$, we get the lower bound
$\gamma^2 t[\ln(1/t)-\ln(1/u)-2t]$. Using $t\ln(1/t)\le\lambda h_t\le
t[1+\ln(1/t)]$ proves \eqref{eq:pair}.

For this input $D_f^Y=0$. Counting the pairs seen by Eve gives
\[
             \LL(r)\ge\gamma^2(1-e_\ell)\,\E\sum_i w_i r_{\pi(i)} .
\]
Expanding the independent flags conditional on the input, using the fixed
permutation and $u_i=v_{\pi(i)}$, gives
$\E\sum_i w_i r_{\pi(i)}=\E\sum_i(\bar r_i+\beta P_i)$.

\subsection{A fixed hash for all finite actions}\label{sec:hash}

We use the collision estimate underlying privacy amplification against
quantum side information~\cite{RK,TSSR}. Here the hash must be fixed
before the action is known. We therefore compute the second moment
for our specific ensemble and give a finite selection rule.

Let $B_0=Hd$. After regrouping all the column signals held by Bob according to
their row of origin, each group consists of $B_0$ independent states $\rho_{X_i}$
with fair inputs. It is enough to find one hash for such a group, independent of
the sizes and permutations of the action. With $D=\operatorname{diag}(1-u,u)$ we
have
\[
 b_0=\tr\big[(D^{-1/4}\rho_xD^{-1/4})^2\big]
      =1+2\gamma^2\sqrt{u(1-u)} .
\]
Choose a uniformly random binary $a\times B_0$ matrix. Identify the signs with bits
and write $M$ for the random matrix.
For each hash value $z$ put
\[
 \Delta_z=2^{-B_0}\sum_{\bx}
       \big(\one_{\{M\bx=z\}}-2^{-a}\big)\bigotimes_i\rho_{x_i},
 \qquad D_0'=D^{\otimes B_0}.
\]
This is the difference of the actual subnormalized block and
$2^{-a}D_0'$. Two different inputs collide with probability $2^{-a}$.
Expanding the square and summing over $z$ therefore gives
\[
 \E_M\sum_z\|(D_0')^{-1/4}\Delta_z(D_0')^{-1/4}\|_2^2
       =(1-2^{-a})2^{-B_0} b_0^{B_0}.
\]
Only equal-input terms survive. Apply Schatten H\"older with indices
$4,2,4$ to undo the weighting, using
$\|(D_0')^{1/4}\|_4=1$. Cauchy--Schwarz over $z$ and the hash choice
gives
\begin{equation}\label{eq:hash}
                 \E_M\sum_z\|\Delta_z\|_1
                       \le v:=\sqrt{2^{a-B_0} b_0^{B_0}} .
\end{equation}
Enumerate binary matrices until the sum of weighted squares above
is at most $2^{-B_0} b_0^{B_0}$. This finite search uses only algebraic
comparisons and gives $\sum_z\|\Delta_z\|_1\le v$. Fix this matrix
for every use. The regrouping may involve signals from other uses, but they are all
on Bob's side, and the groups are independent of one another and of $K,F,\Omega,J$.
For $v<1/2$, conditional entropy continuity \cite[Lemma~2]{Winter} bounds the loss
from $a$ bits per group by
\[
                   w_a(v)=2va+(1+v)h(v/(1+v)).
\]
Here we used $v$ as an upper bound on the half trace distance.
The regrouping identifies a product of independent hash blocks even
when the matching crosses uses. Thus $\BB\ge mk+n(a-w_a(v))$.
Combining this with $w_i r_{\pi(i)}\le 2$ proves
\begin{equation}\label{eq:perfect}
              \Score\ge n(Hk+a)-n w_a(v)-2\tau h_t\gamma^2 e_\ell N .
\end{equation}
The separation of scales $t=u^\ell$ in \eqref{eq:pair} permits a small relative
error even though $u$ is tiny enough for \eqref{eq:hash}.

\section{Prediction at all sampling densities}\label{sec:density}

We turn to the converse. The next proposition isolates the part of the
argument that recovers a discrete structure from an arbitrary joint
input distribution.

\begin{prop}[Extraction of a finite action]\label{prop:extract}
Fix the test, the representatives, $k$ and $0<\vartheta<1$.
For all sufficiently large $j$, let $H,\ell$ satisfy
$1/(Hd)\le\gamma^6$ and $\ell\ge2$.
If a distribution on $n$ letters satisfies
\begin{equation}\label{eq:high}
                 \Score\ge n(Hk+a)-\vartheta\tau h_t B_* N ,
\end{equation}
then there is an action on $m=nH$ vertices with
\[
  \operatorname{rej}(\pi)\le
  \frac{2dD_w\vartheta}{\alpha^2d_r\Delta^2}+L2^{-k}+o(1).
\]
The error tends to zero as $j\to\infty$, uniformly over $n,H,\ell$,
the hash matrix and the input distribution.
\end{prop}

The proof occupies this section and the next two. We fix one law
satisfying \eqref{eq:high} throughout. By \eqref{eq:prediction} the signal term
$\LL(r)$ is at most $(1+\beta)N$. All fees in the bracket of \eqref{eq:score} are
nonnegative. Furthermore
\[
 \BB\le \min\{H(K\mid F)+na,\ mk+H(X\mid F)\}\le n(Hk+a).
\]
Indeed the hashes are functions of $X$, and conditioning the classical outputs on
the other quantum systems cannot increase their entropy. Therefore
\begin{equation}\label{eq:initial}
 \begin{split}
 H(K\mid F)&\ge mk-2\tau h_t N,\qquad H(X\mid F)\ge na-2\tau h_t N,\\
 \delta_X&\le\gamma^6+1/(Hd)+2\tau h_t+2\tau\le\delta:=6\gamma^6,\\
 \LL(r)/N&\ge\gamma^2\,\E\sum_i r_i/N-\vartheta B_* .
 \end{split}
\end{equation}
Here we used $1/(Hd)\le\gamma^6$, $\tau\le\gamma^6$, and the
fact that revealing $X_U$ costs at most $\E|U|$ bits. The last line retains only
the nonnegative base charge, using $\E\bar r_i=\E r_i$.

\subsection{Interpolation by strong subadditivity}

For fixed $f$, the set function $J\mapsto L_f(J)$ is supermodular. For fixed
$\Omega$, the entropies in \eqref{eq:loss} are those of
subsystems of a common state, always including $Q_t(X_\Omega)$. By
strong subadditivity~\cite{LR}, the negative of this entropy is
supermodular.
The other terms are modular or constant. Averaging over $\Omega$ gives
\[
 L_f(J_1\cup J_2)+L_f(J_1\cap J_2)\ge L_f(J_1)+L_f(J_2).
\]

The multilinear extension obtained by independent selection has nonnegative mixed
second derivatives at distinct indices. They are expectations of the four-term set
differences. Its pure second derivatives are zero. Thus $\LL$ is convex along any
segment between coordinatewise comparable vectors. For vectors depending on $F$
this comparability can be checked separately for each flag value.

By \eqref{eq:series}, \eqref{eq:prediction}, \eqref{eq:budget} and $\beta\le\gamma^2$,
\begin{equation}\label{eq:coarse}
 \frac{M_J}N\le\gamma^2 l_J+2\gamma^4,\qquad
 \frac{\E L_F(J)}{N}\le\gamma^2 l_J+5\gamma^4 .
\end{equation}
For the first bound use $M_J/N\le 2\lambda\delta+2\lambda C l_J$. The residual
\[
        R(z)=\gamma^2 \E\sum_i z_i/N+5\gamma^4-\LL(z)/N
\]
is nonnegative everywhere and concave on the segments just specified.
Equation~\eqref{eq:initial} implies $R(r)\le6\gamma^4$. Put $q_*=\omega=1/6$. We
can write $r=\omega q_*\one+(1-\omega)r'$ with $q_*\one\le r'\le\one$, so
$R(q_*)\le36\gamma^4$. Next, for any $0\le q\le1$, write
\[
                \tfrac16=\tfrac16 q+\tfrac56\big((1-q)/5\big).
\]
The endpoints are uniform vectors. It follows that $R(q)\le216\gamma^4$ for
\emph{all} densities. In this argument the input law never changes. Giving Bob
every column in Section~\ref{sec:signals} made his deficit in \eqref{eq:loss}
independent of the column mask. Without interpolation, good prediction at one
density could result from a global erasure code.

\subsection{Classical entropy curves}

Let $S,T$ be new independent Bernoulli masks of densities $s,q$ selecting
coordinates of $X,V$ respectively. They are independent of the preceding data and
auxiliary noise. Define
\begin{equation}\label{eq:curves}
 \begin{split}
 G(s,q)&=N(s+q)-H(X_S,V_T\mid F',S,T),\\
 M(s,q)&=\sum_i\E\big[\E[X_i\mid F',S,T,X_{S\setminus\{i\}},V_T]^2\big].
 \end{split}
\end{equation}
All entropies of selected strings are conditional on the masks.
The following table distinguishes the masks in the signal families
from the independent masks introduced in the analysis.
\begin{center}
\small
\begin{tabular}{@{}lll@{}}
\toprule
Mask & Inclusion probability & Use in the argument\\
\midrule
$\Omega$ & $\tau w_i$ given $F$ & Row qubits at Eve\\
$J$ & $r_j$ given $F$ & Column qubits at Eve, varied in $\LL$\\
$U$ & $2\tau$ & Common record $F'=(F,U,X_U)$\\
$S$ & $s$ & Read $X_S$, omitting the predicted bit\\
$T$ & $q$ & Read $V_T$ in the prediction experiment\\
\bottomrule
\end{tabular}
\end{center}
At $s=0$, \eqref{eq:prediction} and the preceding interpolation imply
\begin{equation}\label{eq:uniform}
     M(0,q)/N\ge q\gamma^2-220\gamma^4,\qquad
     1-H(V\mid F')/N\le230\gamma^4 .
\end{equation}
In detail, $(1+\beta)M(0,q)/N\ge q\gamma^2-216\gamma^4$. At $q=1$ retain the final
bracket of \eqref{eq:budget} and bound the left side below by $M(0,1)/(2\lambda)$.
This gives $\delta+221\gamma^4/(2\lambda)$ as an upper bound on the normalized
deficit of $V$.

The derivatives of $G$ have a useful information-theoretic form.
For a single family of erased coordinates, the first derivative is
the basis of the area theorem for erasure channels~\cite[Sec.~III]{MMRU}.
The second derivative sums conditional pairwise mutual informations
\cite[Eqs.~(3.2)--(3.3)]{Montanari}. Here we vary the row and column
densities separately. Holding one density fixed, we differentiate
the other mask probabilities by taking differences between inclusion
and exclusion.
Thus $G_s$ is the sum over $i$ of $1-H(X_i\mid F',S,T,X_{S\setminus\{i\}},V_T)$.
Its second derivative $G_{ss}$ is the sum over ordered $i\ne j$ of
\[
            I(X_i:X_j\mid F',S,T,X_{S\setminus\{i,j\}},V_T).
\]
The formula for $G_{qq}$ exchanges the two families. The conditional
mutual informations are nonnegative, so $G$ is separately convex.
Also $2\lambda G_s\ge M$ by \eqref{eq:series}.

Projecting to a subset cannot increase the deficit from the uniform law, so $0\le
G(0,q)/N\le230\gamma^4$. The noise budget gives $G(1,q)/N\le\delta+q C$. The secant
in $s$ between the endpoints bounds $G$ from above, and its tangent at zero bounds
it from below. In the latter bound use $G_s(0,q)\ge M(0,q)/(2\lambda)$. Conditional
mean squares are nondecreasing under additional observations, hence $M(s,q)\ge
M(0,q)$. Finally, for $s<1$,
\[
           M(s,q)\le2\lambda G_s(s,q)
                   \le 2\lambda \frac{G(1,q)-G(s,q)}{1-s}.
\]
Together these bounds give
\begin{equation}\label{eq:curvesbound}
 \begin{aligned}
 |G(s,q)/N-sqC|&\le230\gamma^4  &&(0\le s\le1),\\
 |M(s,q)/N-q\gamma^2|&\le K_0:=1024\gamma^4 &&(0\le s\le1/2).
 \end{aligned}
\end{equation}
In the second line the upper error is at most
$\gamma^4+4\lambda(\delta+230\gamma^4)$. Both inequalities hold for every
$q\in[0,1]$. The nearly bilinear
behavior of $G$ controls correlations within each string. The slope
of $M$ will give complementary information about correlations between
the two strings.

\section{Recovering a signed permutation}\label{sec:rounding}

We predict most column bits by individual row bits, allowing a sign
change. The assignment can use a row several times. We
then show that repeated assignments decrease the score at order
$\gamma^4$ and use this to obtain a permutation.

Set $\rho=\gamma^{1/8}$, so $3\rho<1/2$. Average the preceding estimates over
independent uniform $s,q$ in $[\rho,2\rho]$, and let
\[
                    Z=(F',S,T,X_S,V_T).
\]
All records can be taken finite. For instance a particular $S_0$ has probability
$\rho^{-1}\int_{\rho}^{2\rho}x^{|S_0|}(1-x)^{N-|S_0|}\,dx$, and independently the
same formula gives the law of $T$. Given the masks, the densities give no further
information about the data. We differentiate at fixed densities and then integrate.
No density variable is needed in $Z$.

For the next three subsections only, use $A,B$ for the conditional
covariance matrices of $X,Y$ given $Z$, and $L$ for their conditional
cross covariance, with rows indexed by $X$. Set the $Y$ coordinates in $T$ to zero
in these matrices, and observe that the rows in $S$ already have zero variance. Let
$a'_i=\E[X_i\mid Z]$ and $b'_j=\E[Y_j\mid Z]$ on the unread columns. Denote by
$\off$ deletion of the diagonal and by $\|\cdot\|_F$ the Frobenius norm.

\subsection{Conditional covariance estimates}

Set
\[
    U_A=\frac{8K_0}{\rho^2},\qquad U_B=U_A/\gamma^4,\qquad
    E_L=4\rho+\gamma^2+\frac{2K_0}{\rho\gamma^2}.
\]
We claim
\begin{equation}\label{eq:covariance}
 \frac{\E\|\off A\|_F^2}N\le U_A,\quad
 \frac{\E\|\off B\|_F^2}N\le U_B,\quad
 \frac{\E\|L\|_F^2}N\ge1-E_L .
\end{equation}
For the first two bounds, take secants of length $\rho$ extending outwards at the
endpoints of the averaging interval in \eqref{eq:curvesbound}. In each direction
the upper derivative at $2\rho$ and the lower derivative at $\rho$ differ from the
linear reference slope by at most $2NK_0/\rho$ on their respective sides. For
example, with $q$ fixed,
\[
 \frac1\rho\int_\rho^{2\rho}G_{ss}(s,q)\,ds
 =\frac{G_s(2\rho,q)-G_s(\rho,q)}{\rho}\le \frac{4NK_0}{\rho^2}.
\]
The same estimate holds with $s,q$ interchanged. For two signs, the absolute
covariance is at most the $\ell^1$ distance of the joint law from the product of
its marginals. By Pinsker's inequality in bits
\cite[Theorem~10.8.1]{Wilde}, its square is at most $2\lambda$ times
the mutual information. Apply this conditionally and count only the event that both
coordinates are unread. Its probability factor is at most one. For distinct
$j,l\notin T$,
\[
             \Cov(V_j,V_l\mid Z)=\gamma^2\Cov(Y_j,Y_l\mid Z).
\]
The noises at unread columns remain independent of each other and of the data given
$Z$. Squaring accounts for the factor $\gamma^{-4}$ in $U_B$.

For the last estimate, differentiate $M(s,q)$ with respect to $q$. Conditional on
the old observations, revealing a binary variable increases the mean square of a
prediction by the squared covariance divided by the variance of the observation.
This is exact because every function of a binary variable is affine. Using the
independent noise in $V_j$ gives, at fixed $s,q$,
\[
 \E\sum_{i\notin S,\,j\notin T}\frac{L_{ij}^2}{1-\gamma^2(b'_j)^2}
             = (1-s)(1-q) M_q(s,q)/\gamma^2 .
\]
The two factors account for the omitted $X_i$ and the as yet unobserved $V_j$. Each
denominator is at least $1-\gamma^2$. Integrating the nonnegative derivative in $q$
and using the endpoint bounds for $M$ gives the lower bound
\[
 (1-\gamma^2)(1-2\rho)^2
 \left(1-\frac{2K_0}{\rho\gamma^2}\right)
\]
for $\E\|L\|_F^2/N$ when the last factor is positive. This proves
\eqref{eq:covariance}, with the trivial zero bound otherwise.

\subsection{Removing large eigenvalues}

Let $P$ project onto the eigenvalues of $A$ at most $1+\rho$, and $Q$ onto those of
$B$ at most $\gamma^{-1/2}$. Set $L'=PLQ$ and
\[
 \begin{split}
 E_P&=(1+1/\rho)\sqrt{U_A(1+U_B)},\qquad
 E_Q=(1+\rho)\sqrt\gamma(1+U_B),\\
 D_0&=E_L+E_P+E_Q,\qquad K_L=(1+\rho)/\sqrt\gamma .
 \end{split}
\]
The joint covariance is positive semidefinite. Consequently $L=A^{1/2}J_0B^{1/2}$
for a contraction $J_0$, restricting to supports in the singular case. The diagonal
of $A$ is bounded above by $I$. On a unit eigenvector of eigenvalue $z>1+\rho$, the
norm of the off-diagonal part applied to that vector is at least $z-1$. Summing
over these eigenvectors gives
$\|(I-P)A\|_F\le(1+1/\rho)\|\off A\|_F$.
By Cauchy--Schwarz for the trace and then over $Z$,
\[
 \E\|(I-P)L\|_F^2
 \le\sqrt{\E\|(I-P)A\|_F^2\,\E\|B\|_F^2}\le NE_P .
\]
The second loss satisfies
$\|PL(I-Q)\|_F^2\le(1+\rho)\tr[B(I-Q)]
 \le(1+\rho)\sqrt\gamma\|B\|_F^2$.
These losses are orthogonal. Thus
\[
           \E\|L'\|_F^2\ge N(1-D_0),\qquad \|L'\|_\infty^2\le K_L ,
\]
where $\|\cdot\|_\infty$ is the operator norm. Predict the unread $Y$ bits by
$(L')\T(X-a')$. The conditional cross term is $\tr[(L')\T L]=\|L'\|_F^2$, and the
second moment of the predictor is at most $(1+\rho)\|L'\|_F^2$. The expected total
squared error is therefore at most $N(D_0+\rho)$. The targets and predictors on $T$
are zero.

\subsection{From a linear predictor to one signed bit}

The average conditional deficit of the unread $X$ string from its maximum entropy
is at most $Nz_0$, where
\[
                 z_0=\delta+2\rho C,\qquad w_0=\sqrt{\lambda z_0/2}.
\]
Indeed, revealing the $|S|$ selected bits costs at most $|S|$ bits, which also
disappear from the target length, and $V_T$ costs at most $|T|C$ in mutual
information. Conditional on each $Z$, sequentially couple the unread string to
independent fair bits $X^*$. At each step, given both prefixes, maximally couple
the next $X$ bit, with its law conditional on the original prefix and $Z$, to a
fair bit. Then draw the remaining variables from their original conditional law
given $Z$ and the full $X$ string. This preserves the original joint law of
$X,Y,Z$. At a step with conditional bias $b$ the mismatch probability is
$|b|/2$. By \eqref{eq:series}, $b^2\le 2\lambda d_2(b)$.
The entropy chain rule and Cauchy--Schwarz bound the expected number
of mismatches by $Nw_0$. Subadditivity gives the marginal estimate
$\E\sum_{i\notin S}(a'_i)^2\le2\lambda Nz_0$.

Use $(L')\T X^*$ to predict the original $Y$, restricting the coefficient matrix to
unread coordinates. Replacing $X$ by $X^*$ and removing the means gives an expected
total squared error at most $ND_*$, where
\[
               D_*=2(D_0+\rho)+4K_L(4w_0+2\lambda z_0).
\]
This follows twice from $\|x+y\|^2\le2\|x\|^2+2\|y\|^2$. The potentially large
$K_L$ multiplies a correspondingly small coupling cost.

We now use a stability argument in the spirit of the
Friedgut--Kalai--Naor theorem~\cite{FKN}. That theorem describes
Boolean functions close to affine functions on the discrete cube.
Here the target sign $Y_j$ can remain random even given $X^*$, and
we also need to bound the number of columns assigned to one row.
The following moment calculation handles both points.

Fix $Z$ and an unread column $j$. Denote the conditional squared
error by
\[
              h_j=\E[(Y_j-(L'_j)\T X^*)^2\mid Z].
\]
Let $f=\sum_i c_i X_i^*$ be the best linear predictor without a constant, so
$c_i=\E[X_i^*Y_j\mid Z]$. The independent fair signs are orthonormal, hence
$s_f=\sum c_i^2\in[1-h_j,1]$, and the coefficients are within Euclidean distance
$\sqrt{h_j}$ of the column $L'_j$. By expanding even moments,
\[
           \E f^4=3s_f^2-2\sum_i c_i^4,\qquad \E f^6\le15s_f^3\le15 .
\]
For the sixth moment, every surviving monomial has even multiplicities and is
counted at least once by the $15$ pairings. All expectations in this paragraph are
conditional on $Z$. Using $Y_j^2=1$,
\[
 \E f^4-s_f=\E[f^2(f-Y_j)(f+Y_j)]
       \le\sqrt{2h_j\,\E(f^6+f^4)}\le6\sqrt{h_j}.
\]
For $h_j\le10^{-4}$ it follows that
$\max_i c_i^2\ge\sum_i c_i^4\ge1-8\sqrt{h_j}$.
Choosing the largest absolute coefficient and its sign gives error probability at
most $4\sqrt{h_j}$. The corresponding entry of $L'$ has magnitude at least $1/2$.
Each row is therefore chosen at most $4K_L$ times. Discard columns with larger
$h_j$, including any situation with no available row. The coefficients, and hence
the choices, are functions of the
conditional law given $Z$.

Discard also all columns in $T$. Replace $X^*$ by $X$ using the multiplicity bound,
and apply Cauchy--Schwarz to sum the $\sqrt{h_j}$. We have constructed a partial
assignment of columns $j\notin T$ to signed rows $i\notin S$, depending only on
$Z$. It has maximum multiplicity $4K_L$ and
\begin{equation}\label{eq:partial}
 \frac{\E[\#\text{discarded}+\#\text{sign errors}]}{N}
 \le \delta_0:=2\rho+10^4D_*+4\sqrt{D_*}+4K_L w_0 .
\end{equation}
Ties can be broken deterministically. No unread column noise has entered the rule.
A row may still be used more than once.

\subsection{The fourth-order cost of repeated rows}\label{sec:fourth}

The $O(\gamma^4)$ uncertainty in \eqref{eq:coarse} is larger than the scale
$B_*=\gamma^{4+1/32}$ at which we compare labels. We now replace it by a
nonpositive multiplicity correction and an explicit $o(B_*)$ remainder.

Let $J$ be any mask drawn from $F$ and fresh coins, independently
of $U,S,T$, the underlying data and the noise given $F$. In particular $J$ may be a
deterministic function of $F$. With the rule of \eqref{eq:partial}, let $I_J$
consist of the rows reached by at least one retained column in $J$. Define
\[
 \begin{split}
 e_1&=\frac{4\rho+(1+2\rho)\gamma^2+2\delta/\gamma^2}{1-2\rho},\\
 e_2&=\sqrt{e_1+\gamma^2}
       \left(\sqrt{1+e_1}+\sqrt{1+\gamma^2+2\delta/\gamma^2}\right),\\
 e_3&=4\delta_0+4K_L\gamma^2+e_2,\qquad
 R_4=\gamma^4 e_3/3+2\gamma^6+2\delta .
 \end{split}
\]

\begin{lemma}[Multiplicity penalty]\label{lem:fourth}
For every such $J$, using the same partial assignment,
\begin{equation}\label{eq:fourth}
 \boxed{\displaystyle
 \frac{M_J}N\le\gamma^2 l_J
       -\frac{\gamma^4}{6}\left(l_J-\frac{\E |I_J|}N\right)+R_4 .}
\end{equation}
\end{lemma}
\begin{proof}
For each row introduce the richer prediction
\[
        m_i'=\E[X_i\mid F',J,S,T,X_{S\setminus\{i\}},V_{J\cup T}].
\]
At fixed $q$, average over $F',J,T$ and consider the function
\[
 G_J(s)=Ns+\E|J\cup T|-H(X_S,V_{J\cup T}\mid F',J,S,T)
\]
with $S$ sampled at density $s$. As in Section~\ref{sec:density}, it
is convex and nonnegative. Its derivative controls the second moment
of the richer prediction, and $G_J(1)\le N\delta+C\E|J\cup T|$ by
the noise budget. Use the secant from $s$ to $1$, then average over
$s,q$. Since $\E|J\cup T|\le N(l_J+2\rho)$ and $s\le2\rho$, we get
\begin{equation}\label{eq:secant}
 \frac1N\sum_i\E (m_i')^2
    \le\frac{2\lambda}{1-2\rho}\big[\delta+C(l_J+2\rho)\big]
    \le\gamma^2(l_J+e_1).
\end{equation}
We will also use this estimate for the weighted terms in the next section.

If $M_J/N\le\gamma^2 l_J-\gamma^4$, \eqref{eq:fourth} follows immediately since
$l_J\le1$. Otherwise, the mean squared distance between the two predictions, summed
over rows, equals the difference of the sums of their second moments. Indeed,
$m_i(J)$ is the conditional expectation of $m_i'$ given the smaller record. By
\eqref{eq:secant} the distance squared is at most $N\gamma^2(e_1+\gamma^2)$.
Cauchy--Schwarz and the upper bound in \eqref{eq:budget} imply
\begin{equation}\label{eq:squareerror}
         \frac1N\sum_i\E\big|(m_i')^2-m_i(J)^2\big|\le\gamma^2 e_2 .
\end{equation}

Conditional on $Z,J$, let $k_i$ count retained columns in $J$ assigned to row $i$.
Write $Z'_i$ for the sum of their $V_j$ with the assigned signs, and $d_i$ for the
sum of their conditional sign mismatch probabilities. The unread noises are
independent. Hence
\[
 \E[X_i Z'_i\mid Z,J]\ge\gamma(k_i-2d_i),\qquad
 \E[(Z'_i)^2\mid Z,J]\le k_i[1+(k_i-1)\gamma^2].
\]
We can replace $X_i$ by $m_i'$ in the first expectation. To verify this even when
the richer record lacks $X_i$, multiply $Z_i'$ by any bounded function of $Z,J$.
The product is zero on $i\in S$, because no column is assigned to a read row. On
$i\notin S$ it is determined by the record defining $m_i'$. Thus the conditional
expectation identity applies to every such test function.

Now expand the conditional expectation of $(m_i'-\gamma Z_i')^2\ge0$. We obtain
\[
      \E[(m_i')^2\mid Z,J]\ge
          \gamma^2[k_i-4d_i-k_i(k_i-1)\gamma^2].
\]
The sum of the $k_i$ is $|J|$ minus discards in $J$, and $\sum_i k_i(k_i-1)\le4 K_L
N$. The expected total of discards and sign errors is bounded by
\eqref{eq:partial}. Sum over occupied rows and use \eqref{eq:squareerror} to get
\[
        \sum_i\E[\one_{\{i\in I_J\}}m_i(J)^2]\ge N\gamma^2(l_J-e_3).
\]
The absolute value in \eqref{eq:squareerror} allows multiplication by this random
indicator even though the original predictor cannot reconstruct $I_J$. Apply
$v^2\ge2\gamma^2 v-\gamma^4$ to $v=m_i(J)^2$ on occupied rows and use zero
elsewhere. This yields
\[
 \frac{1}{N}\sum_i\E m_i(J)^4
      \ge\gamma^4\big(2l_J-\E |I_J|/N-2e_3\big).
\]
The first two terms of \eqref{eq:series} on the left of \eqref{eq:budget} now give
\[
  M_J+\tfrac16\sum_i\E m_i(J)^4
      \le 2\lambda\delta N+(\gamma^2+\gamma^4/6+2\gamma^6)Nl_J .
\]
Rearrangement gives \eqref{eq:fourth}.
\end{proof}

\subsection{Completing a permutation}

Let $J_1=\{j:R_j=1\}$. Interpolate first between $0$ and $r/r_+$, then express
$r/r_+$ as a convex combination of $\one_{J_1}$ and $\one$. Each pair of endpoints
is comparable in every flag branch. Thus
\begin{equation}\label{eq:three}
 \LL(r)\le(1-r_+)\LL(0)+(r_+-r_-)\LL(\one_{J_1})+r_-\LL(1).
\end{equation}
By \eqref{eq:prediction} and \eqref{eq:fourth}, the value of $\LL$ at each endpoint
is at most $N(\gamma^2 l_J+B_*+2R_4)$ for the corresponding mask $J$. The densities
interpolate exactly and $r_-=1/3$. Isolate the full-density endpoint using
\eqref{eq:initial} to get
\[
  \LL(1)/N\ge\gamma^2-6B_*-6R_4,\qquad
  M_{[N]}/N\ge\gamma^2-7B_*-6R_4 .
\]
Applying \eqref{eq:fourth} with all columns present bounds the expected fraction of
unoccupied rows by $42(B_*+R_4)/\gamma^4$. At each occupied row keep just one
assigned column. Complete the remaining rows and columns in index order, assigning
arbitrary signs there. The result is a permutation $\pi_Z$ from rows to columns
with signs $\sigma_i$. The set $\GG$ of occupied rows depends only on $Z$. For
these rows, $i\notin S$ and $\pi_Z(i)\notin T$. In total,
\begin{equation}\label{eq:perm}
 \frac1N\E\left[|\GG^c|+
      \sum_{i\in\GG}\one_{\{X_i\ne\sigma_iY_{\pi_Z(i)}\}}\right]
       \le\eta:=\delta_0+\frac{42(B_*+R_4)}{\gamma^4}.
\end{equation}
This construction fixes a single rule $Z\mapsto(\pi_Z,\sigma)$.
The rule uses neither the physical column mask $J$ nor the unread
noise. It does depend on both families of flags, an issue we now address.

\section{Recovering one action for all words}\label{sec:action}

The next step is to show that the matched endpoints carry the same
table at most positions. Only the term of order $B_*$ in the score
distinguishes the tables.

\subsection{The weighted prediction bound}\label{sec:weights}

Now use the physical mask $J$ at rates $r$, drawn with fresh coins given $F$. Put
\[
 W_i=\one_{\{i\in\GG\}}\sigma_i V_{\pi_Z(i)}\one_{\{\pi_Z(i)\in J\}} .
\]
On $i\in S$ we always have $W_i=0$. Otherwise the record for the richer prediction
$m_i'$ in the proof
of Lemma~\ref{lem:fourth} contains $Z,J$ and all the $V$ values needed
to construct $W_i$. Hence $\E m_i' W_i=\E X_i W_i$. The unread noises are
independent, and $\pi_Z$ is a permutation, so \eqref{eq:perm} gives
\[
 \sum_i\E m_i'W_i\ge N\gamma(l_J-2\eta),\qquad
 \sum_i\E W_i^2\le N l_J .
\]
Together with \eqref{eq:secant} this implies
$\sum_i\E|m_i'-\gamma W_i|^2\le N\gamma^2(e_1+4\eta)$.
Multiply by $0\le A_i\le1$ and compare the two squares by Cauchy--Schwarz. Since
$A_i$ is known to the old predictor we can use one-sided conditional Jensen for the
change from $m_i(J)$ to $m_i'$. With
$e_4=\sqrt{e_1+4\eta}\,(1+\sqrt{1+e_1})$,
we obtain
\begin{equation}\label{eq:weighted}
 \sum_i\E A_i m_i(J)^2
 \le\sum_i\E A_i(m_i')^2
 \le\gamma^2\E\sum_i A_i r_{\pi_Z(i)}+N\gamma^2 e_4 .
\end{equation}
The last step drops the good-row indicator and averages over $J$ with the
permutation fixed given $Z$. In \eqref{eq:prediction} use \eqref{eq:fourth} for the
unweighted part and \eqref{eq:weighted} for the weighted part to get
\begin{equation}\label{eq:actual}
 \LL(r)\le\gamma^2\E\sum_j r_j+B_*\E\sum_i A_i r_{\pi_Z(i)}
                         +N(R_4+B_*e_4) .
\end{equation}
The error of order $\gamma^4$ in \eqref{eq:coarse} would diverge after division by
$B_*$. This explains why controlling the fourth-order term on the same law was
necessary.

\subsection{Resampling the public flags}\label{sec:bias}

Since the matching rule in \eqref{eq:actual} uses $A$ and $R$,
the product $A_i r_{\pi_Z(i)}$ can be biased by the selection of
the destination. We control this bias by the small entropy deficit
per bit of the two strings.

Let
\[
 \eta'=\max\{\eta,\delta+2\rho+2\rho C\},\qquad
 e_5=4\big[2(\eta'+h(\eta'))+h(3\eta')\big].
\]
Take $3\eta'<1/2$. The entropy estimate of Section~\ref{sec:rounding} and \eqref{eq:perm} imply
\[
 H(X\mid Z)\ge N(1-\eta'),\qquad
 H(Y\mid Z)\ge N[1-\eta'-h(\eta')].
\]
Indeed, given $Y,Z$, the signed permutation predicts $X$ with mean bit error at
most $\eta'$. The conditional entropy of $X$ given $Y,Z$ is therefore at most
$Nh(\eta')$.

\begin{lemma}[Adaptive labels]\label{lem:debias}
For the same signed permutation,
\begin{equation}\label{eq:bias}
 \left|\E\sum_i A_i r_{\pi_Z(i)}
        -\E\sum_i a_i\bar r_{\pi_Z(i)}\right|\le Ne_5 .
\end{equation}
\end{lemma}
\begin{proof}
Conditional on the raw input, all the other parts of $Z$ can be generated from
seeds independent of the flag coins. In particular $Z$ contains neither $\Omega$
nor $J$. For each $i$, replace just $A_i$ with a fresh fair bit, holding all other
data fixed. Call the new record $Z^i$. Apply the original rule to $Z^i$.
All flag configurations have positive probability conditional on the
input, so this operation stays within the support of the original
record. Use jointly independent fair replacements for the separate
experiments. Every flag probability and its complement exceed $1/4$, so the
distribution under one fair replacement has density at most $2$ relative to the
original one. A fresh replacement at the true input-dependent probability has
density at most $2$ relative to a fair replacement.

Write $p_i=\pi_Z(i)$ and $q_i=\pi_{Z^i}(i)$. If $p_i\ne q_i$, the old and new
signed predictions give a prediction of $Y_{p_i}$ from $Y_{q_i}$ by a known sign.
Set $D_i$ equal to its error bit on that event and to zero otherwise. Summing old
and new errors,
$\sum_i\PP(D_i=1)\le3N\eta'$. For the new error compare the $i$th row alone using
the first density bound. No restriction on how many other rows change is needed.

Given $Z$ and all the fair replacement bits, draw an arrow $p_i\to q_i$ for each
changed destination. The sources are distinct. The targets can repeat. Expand the
conditional entropy of $Y$ in a uniformly random order independent of everything
else. With probability $1/2$ the target of a given arrow occurs earlier than the
source. The entropy of the source bit in this case is bounded by the entropy of
$D_i$ given the record and the replacements. Otherwise use one bit. The fair
replacements are independent of $(Y,Z)$. Thus averaging over all orders and using
concavity of $h$ gives
\[
 H(Y\mid Z)\le N-\tfrac12\E\#\{i:p_i\ne q_i\}
                         +\tfrac12 N h(3\eta').
\]
The fraction of changed destinations in expectation is at most $2[\eta'+h(\eta')]+h(3\eta')$.

Return to true resampling at cost at most a factor of two in this fraction. Write
$\widetilde\pi^{\,i}$ for the new permutation. In the $i$th summand it is
independent of the original $A_i$ given the input, the other flags and the
independent seeds. Its joint law with the input and the other flags is the same as
that of the original permutation. Consequently
\[
 \E[(A_i-a_i)r_{\pi_Z(i)}]
     =\E\big[A_i(r_{\pi_Z(i)}-r_{\widetilde\pi^{\,i}(i)})\big].
\]
The absolute value is bounded by the probability of a changed destination.

Next write the partially corrected sum as $\sum_j a_{\pi_Z^{-1}(j)}r_j$. Apply the
identical argument to the inverse signed permutation, resampling $R_j$ and using
$H(X\mid Z)$. The coefficients $a_i$ are in $[0,1]$ and depend only on the original
input. Thus the cost is bounded by the probability that the inverse
permutation changes at $j$, summed over $j$. Adding the two resampling costs proves
\eqref{eq:bias}.
\end{proof}

Expanding the product of the two means gives
\begin{equation}\label{eq:price}
   \sum_i a_i\bar r_{\pi_Z(i)}
    =\sum_i P_i-\frac{\alpha^2d_r}{2}\sum_i(u_i-v_{\pi_Z(i)})^2 .
\end{equation}
Here the sums of functions of a single column are preserved because $\pi_Z$ is
bijective. Substitute \eqref{eq:actual}--\eqref{eq:price} into \eqref{eq:score},
use $\BB\le n(Hk+a)$ and the high-score assumption \eqref{eq:high}. Every unequal
pair has squared distance at least $\Delta^2$. Therefore
\begin{equation}\label{eq:labels}
 \frac{1}{N}\E\,\#\{i:u_i\ne v_{\pi_Z(i)}\}
 \le e_{\rm tag}:=
  \frac{2(\vartheta+R_4/B_*+e_4+e_5)}{\alpha^2d_r\Delta^2}.
\end{equation}
Since distinct tables have disjoint representative sets, the same
bound holds for the expected fraction of table disagreements.

\subsection{Consistency of the word evaluations}\label{sec:words}

Delete from $\pi_Z$ every pair with different generator types and complete each
type to a permutation in index order. The deleted pairs already had unequal
representatives, so the total number of bad pairs cannot increase. The result is
$d$ permutations on $m$ vertices, determined by $Z$ alone. Every negative letter
uses the inverse of the corresponding permutation.

Write $\pi_s$ for the resulting permutation of generator $s$.
On a correctly matched edge, the two types of entries in
Section~\ref{sec:tables} give
\[
 C_{ws,v}=C_{w,\pi_s(v)},\qquad
 C_{ws^{-1},v}=C_{w,\pi_s^{-1}(v)}.
\]
The second equality uses the positive edge starting at $\pi_s^{-1}(v)$.
Induction from the rightmost letter gives
$C_{w,v}=C_{\emptyset,\pi_w(v)}$ when all the edges used by $w$ are
correct. Conditional on the data and the action, a uniform root stays
uniform after any sequence of these permutations. A union bound over all steps of
all tested words followed by \eqref{eq:labels} bounds the probability of
encountering any bad table by $dD_w e_{\rm tag}$. The factor $d$ converts an
average over all generator types into an upper bound for any given one.

\point{Ruling out false fixed points}
The action may depend on the identifiers through the flags and the auxiliary
readings. From \eqref{eq:initial} we have
\begin{equation}\label{eq:rootbudget}
 H(K\mid Z)\ge m(k-\eta_K),\qquad
 \eta_K=d(2\tau h_t+2\tau+4\rho)\le d(4\gamma^6+4\rho).
\end{equation}
Indeed $U,S,T$ alone are independent of the input and flags, and $X_U,X_S,V_T$ cost
at most the expected number of bits read. The packing factor $H$ cancels.

Fix $Z$ and a word permutation. On its directed non-loop edges consider the pairs
of root identifiers. In any chain expansion of $H(K\mid Z=z)$ the joint entropy
deficit of two identifiers from $2k$ is at most the sum of their two chain
deficits. Removing conditioning can only increase entropy. Each vertex appears at
most twice, so the sum of all pair deficits, averaged over $Z$, is at most
$2m\eta_K$. For a pair of independent uniform identifiers the probability of
coincidence is $2^{-k}$. For a pair of deficit $D$, Pinsker's inequality
relative to the uniform product law~\cite[Theorem~10.8.1]{Wilde}
bounds the coincidence probability by $2^{-k}+\sqrt{\lambda D/2}$. Averaging over the uniform root
and over $Z$ gives the false-coincidence bound $2^{-k}+\sqrt{\lambda\eta_K}$. On a
true loop, correct tables give exact equality of the full colors.

Every letter passes all local challenges. Outside the errors just bounded the
reported fixed-point bits are correct simultaneously. Thus the expected rejection
probability of the recovered action is bounded above by
\begin{equation}\label{eq:rejection}
                  dD_w e_{\rm tag}+L(2^{-k}+\sqrt{\lambda\eta_K}) .
\end{equation}
Thus some value of $Z$ gives a finite action with mean rejection at most
\eqref{eq:rejection}. The same action works for the entire distribution
of roots and challenges.

\begin{proof}[Conclusion of the proof of Proposition~\ref{prop:extract}]
Substituting \eqref{eq:labels} into \eqref{eq:rejection}, we can take the
error in the proposition to be
\[
 \frac{2dD_w}{\alpha^2d_r\Delta^2}\left(\frac{R_4}{B_*}+e_4+e_5\right)
      +L\sqrt{\lambda d(4\gamma^6+4\rho)} .
\]
The bounds in Appendix~\ref{sec:estimates} show that this is
$O(\gamma^{1/64})$ for fixed test and representatives. None of these
bounds involves the blocklength or the input law.
\end{proof}

\section{An effective gap in coherent information}\label{sec:params}

We now prove Theorem~\ref{thm:gap} using Proposition~\ref{prop:compiler}.
We choose the alphabet and all signal parameters before any blocklength
or input distribution is specified.

\subsection{Choosing the scales}

First take $k\ge1$ with $L2^{-k}<g/8$ and compute the tables, rational
representatives and $\Delta$. Choose rational $0<\vartheta<1$ such that
\[
                    \frac{2dD_w\vartheta}{\alpha^2d_r\Delta^2}<g/8 .
\]
Next take $\gamma=2^{-32j}$ with $j\ge64$ large enough that $3\rho<1/2$, $3\eta'<1/2$, and
\begin{equation}\label{eq:gchoice}
 \begin{split}
 dD_w e_{\rm tag}+L\big(2^{-k}+\sqrt{\lambda d(4\gamma^6+4\rho)}\big)&<g,\\
 \log(1+2\gamma^2\sqrt{\gamma^{12}})&<\gamma^6 .
 \end{split}
\end{equation}
Only evaluate the entropy in $e_5$ after the bound on $\eta'$ holds. Existence follows from
\[
 \begin{array}{llll}
 U_A=O(\gamma^{15/4}),& U_B=O(\gamma^{-1/4}),&
 E_P=O(\gamma^{13/8}),& E_Q=O(\gamma^{1/4}),\\
 D_*=O(\gamma^{1/8}),&\delta_0=O(\gamma^{1/16}),&
 R_4=O(\gamma^{4+1/16}),&\eta=O(\gamma^{1/32}).
 \end{array}
\]
In particular $R_4/B_*,e_4,e_5\to0$. Appendix~\ref{sec:estimates} supplies explicit
bounds and an integer choice of $j$.

Take $\ell=2+\lceil160/(\vartheta\beta)\rceil$, $t=u^\ell$ and $\tau=t^2$. Since
$\ln(1/u)>1/2$, \eqref{eq:pair} gives $e_\ell<5/\ell<\vartheta\beta/32$. Finally
increase $H$ until
\[
 \frac{1}{Hd}\le\gamma^6,\quad v<1/2,\quad
 w_a(v)<\frac{\vartheta\tau h_tB_*Hd}{16},\quad
                  G_0:=\vartheta\tau h_tB_*Hd>64 .
\]
The second line of \eqref{eq:gchoice} gives $\log b_0<\gamma^6$.
Consequently $v$ in \eqref{eq:hash} decreases exponentially in $H$,
whereas $G_0$ grows linearly. We use the explicit size from
Appendix~\ref{sec:estimates}, which also gives a positive rational $G'$
with $64<G'\le G_0\le1.01G'$. Choose the hash as in Section~\ref{sec:hash}.

Set $R_0=Hk+a$. In the perfect case \eqref{eq:perfect} gives $\Score/n\ge
R_0-G_0/8$ for some $n$. In the negative case every distribution at every $n$
satisfies $\Score/n<R_0-G_0$, since \eqref{eq:high} would give an action of
rejection strictly below $g$ by \eqref{eq:rejection}--\eqref{eq:gchoice}.

\subsection{Implementing linear costs}

Add Bob's identifiers and hashes to the bare signals in \eqref{eq:bare}. The
remaining change needed for \eqref{eq:score} is the sum over letters of the
expectations of
\[
  \ell_{\rm cost}(x)=\sum_{i\text{ in } x}
 \big[-(1-\bar r_i)h_u+\tau h_t(1+\beta a_i)
                  -\tau h_t\gamma^2(\bar r_i+\beta P_i)\big] .
\]
For each letter compute a rational $c_x$ satisfying
$|c_x-\ell_{\rm cost}(x)|\le1$. The two binary entropies are computable
real numbers, and all coefficients are rational. A finite rational
formula is given in Appendix~\ref{sec:estimates}. Set
\[
 b=\sum_{x\in\X}\lceil |c_x|\rceil,\qquad M=2b+1,\qquad
 z_x=\frac{b+c_x}{M}.
\]
Append to Bob a register in the state
\[
 (1-z_x)\ket{\perp}\bra{\perp}\ \oplus\ z_x\,\frac{I_{2^M}}{2^M}.
\]
Its preparation is independent of the other outputs given the letter.
The use of two orthogonal sectors lets us compute the entropy added by
the register even in a correlated block.

Let $D^n$ record the sectors and $B_{\rm old}$ denote Bob's original
output. Given $D^n$, the additional state within the sectors is a
product of maximally mixed states on the active sites and pure states
elsewhere. The increase in entropy is therefore
\[
 H(D^n\mid B_{\rm old})+\E\sum_{i=1}^n (b+c_{x_i}).
\]
The first term is a classical-quantum conditional entropy in $[0,n]$.
Write $f_n^{+}$ for \eqref{eq:objective} with these additional
registers. Uniformly in the law $p$,
\[
 \Score+ n(b-1)\le f_n^{+}(p)\le \Score+n(b+2).
\]

\subsection{The separated thresholds}

Apply Proposition~\ref{prop:compiler} with $\epsilon=1$ to the
adjusted families and let $R_*=R_0+b+b'$. In the perfect case the
resulting lower bound per use is $R_*-G_0/8-2$. In the negative case
the upper bound is $R_*-G_0+3$. Since $G_0>64$, the same channel
satisfies
\begin{equation}\label{eq:gap}
 \boxed{\begin{array}{ll}
      \text{Perfect case} & a_n(\N)/n\ \ge R_*-G_0/4 \quad\text{for some }n,\\[2pt]
      \text{Negative case}& a_n(\N)/n\ \le R_*-7G_0/8 \quad\text{for every }n .
 \end{array}}
\end{equation}
Take the rational thresholds
\[
                      l=R_*-3G'/4,\qquad h_*=R_*-G'/3.
\]
The inequalities $G'\le G_0\le1.01G'$ put both thresholds strictly
inside the interval in \eqref{eq:gap}. Their separation is
$5G'/12>8$, proving Theorem~\ref{thm:gap}.\hfill$\square$

\section{Realization by a single memoryless channel}\label{sec:compiler}

We prove Proposition~\ref{prop:compiler} for arbitrary pairs of
signal families $(\xi_x,\zeta_x)$. Two obstacles arise. A quantum
input may exploit coherence between different letters. Moreover, any
purification of the prescribed signals must ultimately be allocated
to the receiver or the environment. We control the first effect by
random controlled unitaries and the second by a recorded projection.

Two precedents for the first step are the retrocorrectable channels
of Bennett et al.~\cite{BDSS} and the random phase coupling channels
of Smith and Smolin~\cite{SS}. In both constructions the channel
chooses random unitaries unknown to the sender and supplies classical
information about that choice at the output. Here the role of the
randomization is to control the entropy of Eve's marginal relative to
the mixture determined by the diagonal of the input.

Throughout this section $m=|\X|$, $H$ denotes a purifying register,
and $d,D,L$ are local dimension parameters. Write
$\pi_A=I_A/\dim A$ and use $+$ as a superscript for the inverse on
the support, extended by zero on the kernel.

\subsection{Orthogonality and the first isometry}

Choose algebraic purifications $\phi_x^{BEH}$ of
$\xi_x^B\otimes\zeta_x^E$ with a common purifying space of dimension
$h$. For instance, vectorize the positive square root of each product
matrix. Index the alphabet by $\{0,\ldots,m-1\}$ and put
\[
 \ket{\Phi_x}_{B_0E_0}=\frac{1}{\sqrt m}\sum_{j=0}^{m-1}
       \exp(2\pi\mathrm i jx/m)\ket{j}_{B_0}\ket{j}_{E_0},
 \qquad \ket{\psi_x}=\ket{\phi_x}\ket{\Phi_x}.
\]
The vectors $\psi_x$ are orthonormal. Absorb $B_0,E_0$ into $B,E$
and write $e=\dim E$ after this enlargement. Define
\[
 E_{xy}=\tr_{BH}\ket{\psi_x}\bra{\psi_y},\qquad
 B_{xy}=\tr_{EH}\ket{\psi_x}\bra{\psi_y}.
\]
Use tensor products for strings. On diagonal letters the two added marginals each
contribute $\log m$ to the entropy, with no dependence on $x$.

\begin{figure}[htbp]
\centering
\begin{tikzpicture}[>=Latex,font=\small,
  stage/.style={draw,rounded corners=1pt,fill=black!3,
    minimum height=12mm,inner sep=4pt,align=center}]
 \node[stage,text width=34mm] (a) at (0,0) {Letter preparation\\and controlled $U_{x,r}$};
 \node[stage,text width=32mm] (b) at (4.8,-1.75) {Measurement\\on $HK$};
 \node[anchor=east] (xz) at (-3,0) {$XZ$};
 \node[anchor=east] (k) at (-3,-2.05) {$K$};
 \draw[->] (xz)--(a);
 \draw[->] (k.east)--(b.west |- k.east);
 \draw[->] (a.south)--(0,-1.45)--node[midway,above]{$H$} (b.west |- 0,-1.45);
 \draw[->] (a.east |- 0,.35)--node[midway,above]{$B,B_1,r$}(9,.35)
              node[right]{Bob};
 \draw[->] (a.east |- 0,-.35)--node[midway,above]{$E,r$}(9,-.35)
              node[right]{Eve};
 \draw[->] (b.east |- 0,-1.45)--node[midway,above]{$Y,l$}(9,-1.45)
              node[right]{Bob};
 \draw[->] (b.east |- 0,-2.05)--node[midway,above]{$l$}(9,-2.05)
              node[right]{Eve};
\end{tikzpicture}
\caption{One use of the channel. The sender supplies all three inputs.
The table index $r$ is independent of the input, whereas $l$ is the
outcome of the measurement. Each party receives both classical records.}
\label{fig:channel}
\end{figure}
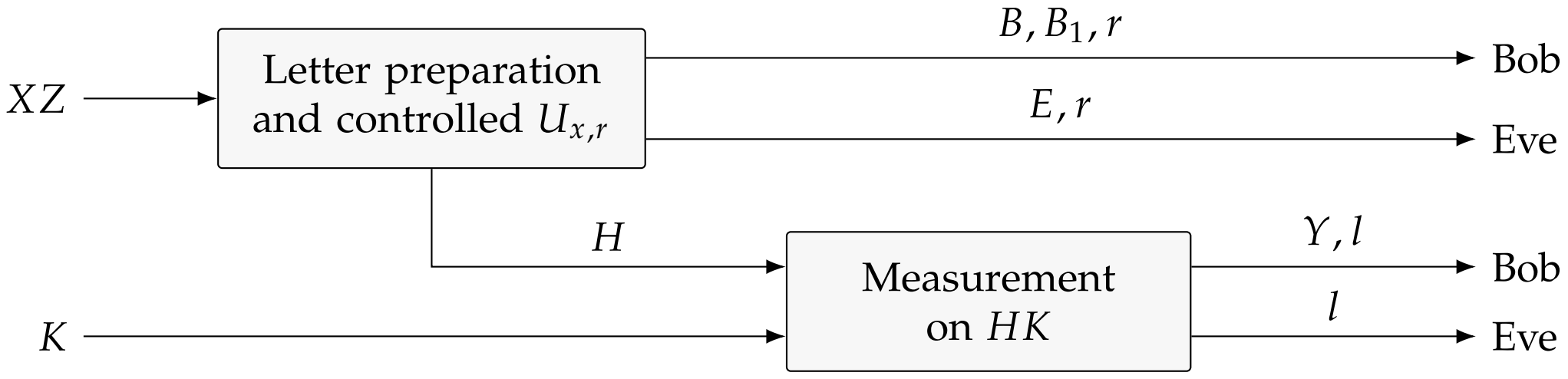

The channel input is $XZK$. The letter register $X$ is quantum of dimension $m$,
$Z$ has dimension $d$, and $K$ is specified in Section~\ref{sec:project}. At fixed
random label $r$ first perform
\[
           \ket{x}\ket{z}\longmapsto
                    \ket{\psi_x}\otimes U_{x,r}\ket z_{B_1}
\]
on $XZ$. Here $r$ indexes a table of independent random unitaries, one per
letter. Each entry is a uniform $d$-dimensional Weyl unitary times
an independent uniform fourth root of unity. The Weyl unitaries act
as $\ket j\mapsto\exp(2\pi\mathrm i b j/d)\ket{j+a\bmod d}$ for
$a,b\in\{0,\ldots,d-1\}$. Superpose the branches with the square
roots of their probabilities and copy the table index in an orthogonal
basis to Bob and Eve. Each branch is isometric by orthogonality of
the $\psi_x$. Bob receives $B_1$. A second isometry acts on $HK$.
Figure~\ref{fig:channel} shows the two stages.

For any $n$-use input trace out $K^n$ temporarily and write the remaining state as
$\omega$ with blocks $\omega_{\ba\bc}$ in the letter basis. The diagonal traces
$p_{\ba}=\tr\omega_{\ba\ba}$ form one possibly correlated classical distribution.
For a fixed table string $\br$, let $b_{\br}$ and $t_{\br}$ be the marginals on
$B^nB_1^n$ and $E^n$ before the second isometry. Define
$\tau_0=\sum_{\ba}p_{\ba}E_{\ba\ba}$. We claim, for $0<s<1$,
\begin{equation}\label{eq:first}
 \begin{split}
 \E_{\br} S(b_{\br})&\le n\log d+
               S\!\left(\sum_{\ba}p_{\ba}B_{\ba\ba}\right),\\
 \E_{\br} S(t_{\br})&\ge S(\tau_0)-n\big[s\log e+\log(1+m^2d^{-s})\big].
 \end{split}
\end{equation}
Averaging the phases eliminates the off-diagonal blocks. Averaging
the Weyl operators then makes $B_1^n$ maximally mixed and independent
of $B^n$, proving the first inequality by concavity of entropy.
We prove the second inequality by bounding the surviving second
moments of the off-diagonal blocks.

\subsection{An environment collision bound}

For brevity set $U_{\ba}=\bigotimes_i U_{a_i,r_i}$. Then
\[
 t_{\br}=\sum_{\ba,\bc} E_{\ba\bc}
                       \tr(U_{\bc}^\dagger U_{\ba}\omega_{\ba\bc}).
\]
For distinct strings, group terms by the nonempty set of differing coordinates $S$
and the ordered substrings $\alpha,\beta$ on $S$, which differ at every position.
Write $v$ for the common substring elsewhere. On the common
positions the two unitaries in $U_{\bc}^\dagger U_{\ba}$ cancel.
Reordering the tensor factors to put $S$ first, we obtain
\[
 \begin{split}
 R_{\alpha\beta}&=\sum_v
       \tr_{Z_{S^c}}\omega_{\alpha v,\beta v}\otimes E_{vv},\\
 T_{\alpha\beta}&=E_{\alpha\beta}\otimes
       \tr_{Z_S}[(U_\beta^\dagger U_\alpha\otimes I)R_{\alpha\beta}],
 \\[-2pt]
 t_{\br}&=\tau_0+\sum_{S\ne\emptyset,\alpha,\beta}T_{\alpha\beta}.
 \end{split}
\]
Here $S$ is implicit in each summand. Writing $\theta_{i,x}$ for the independent
fourth-root phase at
position $i$ and letter $x$, the character of a summand is
$\prod_{i\in S}\theta_{i,\alpha_i}\overline{\theta_{i,\beta_i}}$.
It determines $S$ and both ordered substrings, because the exponents
$1$ and $-1$ are distinct modulo four. Reversing the pair conjugates
the character and takes the adjoint of the summand. Consequently $\E t_{\br}=\tau_0$ and
\[
       \E\,t_{\br}^2=\tau_0^2+
           \sum_{S\ne\emptyset,\alpha,\beta}\E\,T_{\alpha\beta}T_{\alpha\beta}^\dagger .
\]
We use two estimates for the same contribution, with no lower bound on eigenvalues of $\tau_0$.

\point{Decay with the size of the disagreement set}
For fixed $S$ extend $R_{\alpha\beta}$ to all substring pairs. The block matrix
$[R_{\alpha\beta}]$ is positive semidefinite of trace one, by taking a principal
block for each $v$, tracing out $Z_{S^c}$, tensoring with $E_{vv}$ and summing.
Also $[E_{\alpha\beta}]$ is positive with diagonal blocks of trace one. Positive
two-by-two block factorization thus gives
\[
        R_{\alpha\beta}R_{\beta\alpha}\preceq R_{\alpha\alpha},
     \qquad E_{\alpha\beta}E_{\beta\alpha}\preceq E_{\alpha\alpha}.
\]
On $S$ the two table entries at each position are independent. The matrix entry
second moment of $U_\beta^\dagger U_\alpha$ is $\delta_{ik}\delta_{jl}/d^{|S|}$ for
the $ij$ entry times the conjugate $kl$ entry. Indeed, the relative unitary is
uniform over Weyl operators up to a
phase at each position, and those operators divided by $\sqrt d$
form a Hilbert--Schmidt orthonormal basis~\cite{Werner}. Hence
\[
 \begin{split}
 \E T_{\alpha\beta}T_{\alpha\beta}^\dagger
    &=d^{-|S|}E_{\alpha\beta}E_{\beta\alpha}\otimes
                     \tr_{Z_S}(R_{\alpha\beta}R_{\beta\alpha})\\
    &\preceq d^{-|S|}\tau_\alpha,\qquad
       \tau_\alpha=E_{\alpha\alpha}\otimes\tr_{Z_S}R_{\alpha\alpha}.
 \end{split}
\]
For this $S$ we have $\sum_\alpha\tau_\alpha=\tau_0$. Pairing with $\tau_0^+$ gives
a bound of $e^n d^{-|S|}$ since the rank of $\tau_0$ is at most $e^n$.

\point{Bound independent of blocklength}
For any fixed table string the block matrix with diagonal $\tau_\alpha,\tau_\beta$
and upper off-diagonal $T_{\alpha\beta}$ is positive. To see this, dephase the
original letter coordinates outside $S$, restrict the substring on $S$ to
$\alpha,\beta$, and coherently copy that binary alternative to an analysis
register. Apply the same first isometry and retain only $E^n$ and the analysis
register. This gives the indicated subnormalized positive matrix. Increase the
first diagonal block to $\tau_0$ and use the Schur complement on its support to get
\[
                    T_{\alpha\beta}^\dagger\tau_0^+T_{\alpha\beta}
                              \preceq\tau_\beta .
\]
Its trace is at most one.

Combining these bounds gives at most $\min\{1,e^n d^{-|S|}\}\le(e^n d^{-|S|})^s$
per ordered pair. For each $S$ there are at most $m^{2|S|}$ pairs, so
\[
         \E\tr(t_{\br}^2\tau_0^+)\le e^{sn}(1+m^2d^{-s})^n .
\]
The base $e$ here is the dimension of $E$. For density matrices with
$\operatorname{supp}\rho\subseteq\operatorname{supp}\sigma$,
\[
             D(\rho\Vert\sigma)\le\log\tr(\rho^2\sigma^+).
\]
To see this, use the spectral distributions of Nussbaum and
Szko{\l}a~\cite[Eq.~(11)]{NS}. With eigenpairs
$(\lambda_i,\ket i)$ of $\rho$ and $(\mu_j,\ket j)$ of $\sigma$,
set $p_{ij}=\lambda_i|\langle i\mid j\rangle|^2$ and
$q_{ij}=\mu_j|\langle i\mid j\rangle|^2$. On the support of $p$,
the ratio $p_{ij}/q_{ij}$ is $\lambda_i/\mu_j$. Jensen's inequality gives
\[
 D(\rho\Vert\sigma)
 =\sum_{p_{ij}>0}p_{ij}\log\frac{p_{ij}}{q_{ij}}
 \le\log \sum_{p_{ij}>0}\frac{p_{ij}^2}{q_{ij}}
 =\log\tr(\rho^2\sigma^+).
\]
The support condition for $t_{\br}$ follows from its average $\tau_0$.
Now
$S(\tau_0)-\E S(t_{\br})=\E D(t_{\br}\Vert\tau_0)$.
Another use of Jensen proves \eqref{eq:first}. If $X^n$ is diagonal and $Z^n$ is
independent maximally mixed, then for every table string the two entropies have
exactly their target values before the error in \eqref{eq:first}.

\subsection{The measurement of the purifying register}\label{sec:project}

The purifying space $H$ still has to be assigned to physical outputs. Let $L\ge2$
be a multiple of $h$ and let $D$ be a positive integer. Give the input $K$
dimension $k=DL/h$. On $C_0=HK$ of dimension $M=DL$, take coisometries $W_l:C_0\to
Y$ with $W_l W_l^\dagger=I_Y$, $\dim Y=D$. Set $P_l=W_l^\dagger W_l$. We want
nonnegative algebraic reference weights $w_l$ summing to one such that
\begin{equation}\label{eq:design}
 \begin{split}
  \sum_l w_l LP_l&=I,\qquad
  \sum_l w_l L^2 P_l\otimes P_l=a I+b F_{C_0},\\
    a&=\frac{M^2-L}{M^2-1},\qquad b=\frac{M(L-1)}{M^2-1}.
 \end{split}
\end{equation}
Here $F_{C_0}$ swaps two copies. We have $0\le a\le1$ and $0\le b\le1/D$.

\point{An explicit finite design}

Uniformly permute $M$ coordinates onto a $D$ by $L$ grid. With probability
$1/(M+1)$ choose one column uniformly and use in each row the unit vector at that
row's chosen coordinate. With probability $M/(M+1)$ use a flat vector on each row
with independent uniform fourth-root phases on its $L$ coordinates and
normalization $1/\sqrt L$. The rows are orthonormal because their supports are
disjoint. Include all choices in $l$, drawing also unused coins if desired.

In either branch $LP_l$ has mean $I$. In the coordinate branch its diagonal second
moment is $L$ at a single point and $L(D-1)/(M-1)$ for two different points. In the
flat branch every product of diagonal entries is one. The only surviving
off-diagonal products are reversed pairs, with expected value $(L-1)/(M-1)$, the
probability of lying in one row. Mixing the two branches gives $a$ for distinct
diagonal pairs, $b$ for distinct reversed pairs and $a+b$ at a single common point.
This proves \eqref{eq:design} using only a finite list.

Apply the single isometry
\[
                  \sum_l\sqrt{w_l L}\,W_l\otimes\ket l\ket l .
\]
Bob receives $Y$ and one label. Eve receives the other label.
The first moment of \eqref{eq:design} is the isometry condition.
For example, on a single input $\rho$ to $HK$, the probability of $l$
is $w_l L\tr(P_l\rho)$. The weights $w_l$ specify a reference law.

\subsection{A moment identity for both outputs}

The calculation uses the weighted second-moment method of
decoupling~\cite{HHWY,DBWR}. The measurement here is a tensor product
of local measurements. Its moment expansion retains one term for
each subset of uses, which lets us control correlations with a
reference of exponentially growing dimension.

Fix the first-stage table string. We treat the cases of discarding
and retaining $Y$ together. For an input $\rho_{C^n R}$ write the subnormalized
label blocks as $w_{\bl}Z_{\bl}$, where $w_{\bl}=\prod_t w_{l_t}$. Let $d_Y$ be the
retained dimension per use, equal to one when tracing out $Y$. In both
applications, forgetting the labels and $Y$ leaves $\rho_R$. Suppose the entries
can be written
\[
 (Z_{\bl})_{\boldsymbol y,\boldsymbol z}
 =\sum_{\boldsymbol i,\boldsymbol j}
       \Big(\prod_t A_{l_t,y_t,z_t}(i_t,j_t)\Big)
       \bra{\boldsymbol i}\rho\ket{\boldsymbol j}
\]
for a kernel satisfying
\[
 \sum_{l,y,z}w_l A_{l,y,z}(i,j)\overline{A_{l,y,z}(u,v)}
      =c\,\delta_{ij}\delta_{uv}+f\,\delta_{iu}\delta_{jv} .
\]
Let $\Gamma=\bigoplus_{\bl} w_{\bl}Z_{\bl}$ and
$q_{\bl}=w_{\bl}\tr Z_{\bl}$. Expanding the logarithm on the
orthogonal blocks gives
\[
 \begin{split}
 D\!\left(\Gamma\,\middle\|\,w^{\otimes n}\otimes
             \pi_Y^{\otimes n}\otimes\rho_R\right)
   &=D(q\Vert w^{\otimes n})+S(R)+n\log d_Y\\
   &\quad -S(RY^n\mid\bl).
 \end{split}
\]
Here the conditional entropy is averaged using $q_{\bl}$.
Dropping the first term and applying the spectral Jensen bound gives
\[
 S(R)+n\log d_Y-S(RY^n\mid\bl)
 \le\log\!\left[d_Y^n\sum_{\bl} w_{\bl}
               \tr\big[Z_{\bl}^2(I\otimes\rho_R^+)\big]\right].
\]
The support condition follows from the $R$ marginal. The weighted trace sum satisfies
\[
 \sum_{\bl}w_{\bl}\tr\big[Z_{\bl}^2(I\otimes\rho_R^+)\big]
 = \sum_{S\subseteq[n]} c^{n-|S|}f^{|S|}
       \tr\big[\rho_{C_S R}^2(I\otimes\rho_R^+)\big].
\]
In an eigenbasis of $\rho_R$ the left trace sum is a weighted sum of squared
absolute matrix entries. Expand the kernel second moment at each site. At the $f$
sites the same ordered pair of indices is retained in the two copies. At the $c$
sites trace the indices independently in the two copies. This gives the displayed
identity.

For $X=\rho_{C_S R}$ and $Z_0=I\otimes\rho_R$ one has
$X\preceq r_S Z_0$ with $r_S=\min\{(\dim C)^{|S|},\dim R\}$.
For a pure state, applying $I\otimes(\rho_R^+)^{1/2}$ to its Schmidt
decomposition gives a vector of squared norm equal to the Schmidt
rank, at most $r_S$. For a mixture, sum the pure-state inequalities. Put
$T=(Z_0^+)^{1/2}X(Z_0^+)^{1/2}$. Then
\[
                \tr(X^2 Z_0^+)=\tr(Z_0T^2)\le r_S\tr(Z_0T)=r_S .
\]
This bound handles singular marginals without a spectral cutoff.

\subsection{Upper bound on every input}

For Eve let $C=C_0$, $R=E^n$ and $d_Y=1$. The kernel for tracing out $Y$ is
$A_l(i,j)=L P_l(j,i)$, so \eqref{eq:design} gives $(c,f)=(a,b)$. The entropy
deficit is $I(R:\bl)$. For any $0<z<1$, bound $r_S$ by $M^{(1-z)|S|}e^{nz}$. The
binomial sum gives
\begin{equation}\label{eq:leak}
      I(R:\bl)/n\le z\log e+\log(1+L^{1-z}D^{-z}).
\end{equation}
Indeed $a\le1$ and $b M^{1-z}\le L^{1-z}D^{-z}$. The bound accommodates the whole
$e^n$-dimensional spectator.

The two label strings $\br,\bl$ are copied to both parties. Their Shannon entropies
cancel in coherent information, leaving conditional entropies in the true label
distribution. For each fixed $\br$ we have
\[
 \begin{split}
 S(B^n B_1^n Y^n\mid\bl)&\le S(b_{\br})+n\log D,\\
 S(E^n\mid\bl)&=S(t_{\br})-I(E^n:\bl).
 \end{split}
\]
The first line uses subadditivity and concavity. The information in
the second line is bounded by \eqref{eq:leak}. Tracing out the
measurement outcomes and the retained system leaves the two marginals
in \eqref{eq:first} unchanged, since the map on $HK$ is trace preserving. The Bell
marginals contribute equal entropies. Thus every input, including arbitrary
entanglement between all auxiliary systems and the letters, has coherent
information at most
\begin{equation}\label{eq:upper}
 \begin{split}
 f_n(p)&+n(\log d+\log D)\\
 &+n\big[s\log e+\log(1+m^2d^{-s})+z\log e+\log(1+L^{1-z}D^{-z})\big].
 \end{split}
\end{equation}

\subsection{A matching lower bound}\label{sec:retain}

Take $X^n$ diagonal with any law $p$. Fill $Z^n,K^n$ with independent maximally
mixed states. For each $\br$ put $R=(BB_1)^n$. Just before the recorded projection
the marginal of $H^n K^n R$ is some $\xi_{H^n R}\otimes\pi_K^{\otimes n}$. The
state $\xi$ may have arbitrary inter-site correlations. For Bob we keep $Y$, so
$C=H$, $d_Y=D$. Contracting out the maximally mixed input gives
\[
          A_{l,y,z}(i,j)=\frac{L}{k}\sum_{t=1}^k
                      W_l(y,it)\overline{W_l(z,jt)} .
\]
Summing against the conjugate over $y,z,l$ with weights $w_l$ gives, by \eqref{eq:design},
\[
 \frac1{k^2}\sum_{t,t'=1}^k
       \left[a\,\delta_{iu}\delta_{jv}\delta_{tt'}
                       +b\,\delta_{ij}\delta_{uv}\right].
\]
Thus $(c,f)=(b,a/k)$. Using the bound $h^{|S|}$ for the weighted trace on each
subset now gives, still at fixed $\br$,
\begin{equation}\label{eq:lower}
 \begin{split}
 S(R)+n\log D-S(RY^n\mid\bl)
 &\le \log\!\left[D^n\sum_{S\subseteq[n]} b^{n-|S|}(a/k)^{|S|}
              \tr\big[\xi_{H_S R}^2(I\otimes\xi_R^+)\big]\right]\\
 &\le n\log[D(b+ah/k)]\le n\log(1+h^2/L) .
 \end{split}
\end{equation}
We used $Db\le1$, $a\le1$ and $hk=DL$. This estimate already covers the average
over the possibly correlated input law $p$.

Eve's conditional entropy after revealing $\bl$ is at most her entropy before the
projection. Since \eqref{eq:first} has the exact target entropies for the chosen
input, its coherent information after the two isometries is at least
\[
               f_n(p)+n(\log d+\log D)-n\log(1+h^2/L).
\]

\subsection{Dimensions and effective construction}

For a positive integer $r_\epsilon$ with $1/r_\epsilon\le\epsilon$, take
\[
 q=2+2r_\epsilon(2e+m^2+h+1),\qquad s=z=1/q,\qquad
 L=hq,\qquad d=2^{q^2},\qquad D=2^{Lq^2}.
\]
Then $d^{-s}=2^{-q}\le 1/q$ and
$L^{1-z}D^{-z}\le L2^{-Lq}\le 1/q$. By
$\log(1+x)\le 2x$ for $x\ge0$, the error per use
in \eqref{eq:upper} is at most $2(2e+m^2+1)/q$ and that in
\eqref{eq:lower} is at most $2h/q$. Both are below $1/r_\epsilon$.

All probabilities, phases and matrix elements in the two isometries
are algebraic. The table and measurement choices are finite lists.
Their composition is thus an effectively specified isometry with the
integer offset $b'=\log d+\log D$. Taking the partial trace of its
Choi matrix over Eve produces the required channel. Maximizing
\eqref{eq:upper} over arbitrary inputs and using the above construction
for a maximizing distribution proves Proposition~\ref{prop:compiler}.
\hfill$\square$

\section{Proof of the main theorem and consequences}\label{sec:rational}

\begin{proof}[Proof of Theorem~\ref{thm:main}]
Apply Proposition~\ref{prop:hard} to a program $e$, then apply
Theorem~\ref{thm:gap} to the resulting test and $g_e$. By
\eqref{eq:capacity} the resulting channel has $Q(\N)\ge h_*$
if $e$ halts and $Q(\N)\le l$ otherwise. It remains to enforce the
positive definiteness and rationality conditions.

Write $J=J_\N$. Mix in a sufficiently small fraction of the completely depolarizing
channel and approximate the result inside the affine space of Hermitian matrices
with the required partial trace. For instance correct an approximation $Y$ over
$\mathbb Q(\mathrm i)$ by adding
\[
              (I_A-\tr_B Y)\otimes I_B/\dim B.
\]
Positive definiteness is open, and the correction vanishes in the
limit of exact approximation. Thus for any rational $v>0$, finite
search finds a Hermitian $J'$ over $\mathbb Q(\mathrm i)$ with
$J'\succ0$, $\tr_B J'=I_A$ and $\|J-J'\|_1<2v$. These tests are
decidable for algebraic matrices~\cite{BPR}. Denote the new channel
by $\N'$.

On every input with a reference, the two output states are within
half trace distance $v$. Indeed, write a pure input as
$(T\otimes I)\sum_i\ket i\ket i$ with $\|T\|_2=1$.
The output difference is $(T\otimes I)(J-J')(T^\dagger\otimes I)$
and $\|T\|_\infty\le1$. Convexity extends the bound to mixed inputs.

For $n$ uses purify the input with a reference $R$ and write the
coherent information as $S(B^n)-S(RB^n)$. Following the telescoping
argument of Leung and Smith~\cite{LS}, replace one use at a time. At each
replacement the marginal excluding the current output $B_i$ is unchanged. Apply
conditional entropy continuity \cite[Lemma~2]{Winter} to both entropies with small
system $B_i$. Taking maxima preserves the uniform estimate
\[
  |a_n(\N)-a_n(\N')|/n\le
        2\big[2v\log\dim B+(1+v)h(v/(1+v))\big].
\]
Choose $v$ effectively to make the right side less than one.
Taking the supremum gives $|Q(\N')-Q(\N)|<1$. An algorithm with
error at most one qubit per use on $\N'$ would therefore approximate
$Q(\N)$ within two. Since $h_*-l>8$, comparing its answer with
$(l+h_*)/2$ decides whether $e$ halts, a contradiction.
\end{proof}

\begin{cor}[Strict thresholds]\label{cor:cut}
On channels with positive definite Choi matrices over
$\mathbb Q(\mathrm i)$ the set
\[
                    \{(\N,r): r\in\mathbb Q,\ Q(\N)>r\}
\]
is $\Sigma^0_1$-complete under computable many-one reductions.
\end{cor}
\begin{proof}
Legality and positive definiteness of a rational Choi matrix are
decidable by exact linear algebra. For membership, \eqref{eq:capacity} turns the
strict inequality into an existential statement about one block and a state with
strict advantage. States $TT^\dagger/\tr(TT^\dagger)$ from nonzero matrices over
$\mathbb Q(\mathrm i)$ form an effective dense set. The entropies admit rational
interval approximations, so strict success can be enumerated.
For hardness, reduce the halting set, which is $\Sigma^0_1$-complete
under many-one reductions~\cite{Soare}, by taking the positive
definite rational approximation above and $r=(l+h_*)/2$. In particular any
uniform one-qubit approximation oracle decides halting. Conversely, a halting
oracle decides the strict lower cut and hence suffices for arbitrary precision by
bisection on the interval from zero to
$\lceil\log\dim B\rceil$.
\end{proof}

The rational threshold in Corollary~\ref{cor:cut} is part of the
input. The fixed-threshold promise problem in
\cite[Conjecture~1.5]{BMZ} asks for a distinction between
$Q\ge 3/4$ and $Q\le 1/4$. In \eqref{eq:gap} the separation has a
uniform lower bound, while the center of the interval depends on
the test.

\begin{cor}[Blocklength bounds]\label{cor:cutoff}
For every total computable positive integer bound $b(\N)$ there is a
channel with positive definite Choi matrix over $\mathbb Q(\mathrm i)$
such that
\[
                    Q(\N)-\max_{1\le n\le b(\N)}a_n(\N)/n>1 .
\]
\end{cor}
\begin{proof}
For a given blocklength one can compute $a_n$ to arbitrary accuracy
by a finite net of purifications. A rational grid followed by
normalization gives an effective net on the unit sphere. Partial trace
and the two output channels contract trace distance. For an output of
dimension $D\ge2$, the entropy error at half trace distance
$\delta\le1/2$ is at most $\delta\log(D-1)+h(\delta)$
by Audenaert's inequality~\cite{Audenaert}. This gives a computable
mesh for both output entropies.

If the displayed difference were at most one on every input, compute
the finite maximum to within $1/4$ and add $1/2$. The resulting uniform
error would be at most $3/4$, contradicting Theorem~\ref{thm:main}.
\end{proof}

\appendix
\section{Explicit parameter choices}\label{sec:estimates}

We give a choice of the signal parameters using integer and rational
arithmetic. All bounds in this appendix refer to the notation of
Sections~\ref{sec:signals}--\ref{sec:params}. Let $j\ge64$ and $x=2^{-j}$. Then
$\gamma=x^{32}$, $\rho=x^4$, $\beta=x^{65}$ and $B_*=x^{129}$. Direct substitution
in Sections~\ref{sec:density}--\ref{sec:action} gives the following bounds.
\[
 \begin{array}{ll}
  U_A=8192x^{120},\quad U_B=8192x^{-8},
    &E_L\le5x^4,\quad E_P\le2^{15}x^{52},\quad E_Q\le2^{15}x^8,\\
  D_0\le6x^4,\quad K_L\le2x^{-16},
    &z_0\le3x^{68},\quad w_0\le2x^{34},\\
  D_*\le16x^4,\quad\delta_0\le17x^2,
    &e_1\le5x^4,\quad e_2\le9x^2,\quad e_3\le80x^2,\\
  R_4\le28x^{130},\quad \eta'\le43x,
    &e_4\le42\sqrt x,\quad e_5\le210\sqrt x .
 \end{array}
\]
For example $1+U_B\le8193x^{-8}$ and $1+1/\rho\le2x^{-4}$, giving the stated
projection losses. We have $C\le\gamma^2$ by \eqref{eq:series}, and
$K_Lw_0\le4x^{18}$. Consequently
\[
 \begin{split}
 D_*&\le14x^4+64x^{18}+48x^{52},\\
 \delta_0&\le2x^4+160000x^4+16x^2+16x^{18},\\
 e_3&\le68x^2+8x^{48}+9x^2,\qquad
 R_4\le(80/3)x^{130}+14x^{192}.
 \end{split}
\]
For $e_5$ use $h(p)\le p\log(\mathrm e/p)\le2\sqrt p$ on $[0,1]$, where $\mathrm e$
denotes the exponential constant. These estimates yield
\[
   R_4/B_*+e_4+e_5\le512\sqrt x,\qquad
   \sqrt{\lambda d(4\gamma^6+4\rho)}\le3\sqrt d\,x^2 .
\]

For positive rational $y$ write $E(y)=1+\lfloor\log_2\lceil y\rceil\rfloor$, the
binary length of its ceiling. Then $2^{E(y)}>y$. Take
\[
 \begin{split}
  k&=E(8L/g),\qquad
  \vartheta=\left(2+\frac{16dD_w}{g\alpha^2 d_r\Delta^2}\right)^{-1},\\
  j&=2\max\{32,E(512/\vartheta),E(24Ld/g)\}.
 \end{split}
\]
Compute $\Delta$ only after choosing $k$. These choices ensure $512\sqrt
x\le\vartheta$ and $3Ld x^2<g/8$. In fact the bound in \eqref{eq:rejection} is then
strictly below $g/2$. The logarithm inequality in \eqref{eq:gchoice} follows from
$\ln(1+y)\le y$ and $\lambda>1/2$.

Choose $\ell$ as in Section~\ref{sec:params}, set $r_*=32j\cdot12\ell$ so
$t=2^{-r_*}$, and put $p_*=\vartheta\tau(r_*t)B_*$. An explicit packing size is
\[
 H=1+\left\lceil\frac{64}{p_*}+\frac{4(128/p_*)^2}{\gamma^6}\right\rceil .
\]
Since $r_*\ge200$,
$r_*t\le h_t\le(r_*+2)t\le1.01r_*t$.
The rational number $G'=p_*Hd$ satisfies $64<G'\le G_0\le1.01G'$. Furthermore $\ln
b_0\le2\gamma^8$, so \eqref{eq:hash} gives $\ln(v^2)\le-\gamma^6 Hd/4$. Hence
$v^{-2}\ge1+\ln(v^{-2})>(128/p_*)^2$. We have $v<p_*/128$ and
$w_a(v)<G'/64+2<G_0/16$. The floor in the hash length is covered by $\gamma^6
Hd\ge1$. The thresholds in Section~\ref{sec:params} can use this explicit $G'$.

\point{Computing the letter costs}
For $p\in[0,1]$ rational and a positive integer $r$, set
\[
 T_r(p)=p\sum_{i=1}^r\frac{(1-p)^i}{i},
 \qquad H_r(p)=T_r(p)+T_r(1-p),\qquad
 h_r(p)=\frac{H_r(p)}{H_r(1/2)} .
\]
The logarithm series and the geometric tail give
$0\le-p\ln p-T_r(p)\le1/(r+1)$, including $p=0$ by continuity.
Write $\delta_r(p)=\lambda h(p)-H_r(p)$. Then
$0\le\delta_r(p)\le2/(r+1)$. Since $H_r(1/2)\ge1/2$,
\[
 |h_r(p)-h(p)|=
 \frac{|h(p)\delta_r(1/2)-\delta_r(p)|}{H_r(1/2)}
 \le\frac4{r+1}.
\]
In $\ell_{\rm cost}(x)$ the coefficients per position of $h_u$ and
$h_t$ have absolute values at most $1$ and $2$, respectively.
For the latter use $0\le P_i\le1$, which follows directly from
$u_i,v_i\in[0,1]$. Taking $r=128(Hd+1)$ and replacing both binary
entropies by $h_r$ gives the required $c_x$ with absolute error at
most $12Hd/(r+1)<1$.

\section{A fixed gap for the permutation test}\label{sec:explicit-source}

Here we derive Proposition~\ref{prop:hard} directly from the tailored
game theorem of Bowen, Chapman and Vidick~\cite[Theorem~2.31]{BCV}.
We use the local constraints of the subgroup test in
\cite[Definition~7.1]{BCLV}. Since the reduction needs only
computability, we can check every question pair throughout a bounded
neighborhood of the root. This gives a test with a single challenge
and $g_e=1/2$.

\subsection{The input game}

We use the conventions for tailored games, synchronous value and
$Z$-aligned strategies in \cite[Definitions~2.18, 2.21, 2.24
and~2.27]{BCV}.
Each question $x$ has $\ell_x$ answer bits, some designated readable.
A pair $xy$ is sampled from a finite distribution. The readable
substrings $r,s$ of the two answers $a,b$ select a finite system of
equations
\[
                c+\alpha\cdot a+\beta\cdot b=0
                  \quad\text{in }\mathbb F_2.
\]
Acceptance requires all the selected equations. For a repeated question
the two answers must agree. A synchronous strategy assigns one projective
measurement $(P_a^x)_a$ to each question, on a common nonzero
finite-dimensional space. Its answer probabilities are
$\operatorname{tr}_m(P_a^xP_b^y)$, where
$\operatorname{tr}_m=\tr/m$ is normalized trace in dimension $m$.

From a program $e$ the cited theorem gives a tailored game with the
following properties.
\begin{itemize}
\item If $e$ halts there is a perfect strategy given by signed
permutation involutions $X_{x,i}$, commuting within each question
and along question pairs of positive weight. The readable involutions
are diagonal in the common signed-permutation basis. The measurements
are the joint spectral projections, with bit $a_i$ corresponding to
the eigenvalue $(-1)^{a_i}$.
\item If $e$ does not halt the synchronous value is at most $1/2$.
\end{itemize}
The finite data are effective. In the verifier encoding of
\cite[Definitions~2.47--2.50]{BCV}, expand the bounded random
computation of the sampler into its finite tree. This gives the
positive-weight pairs. For each such pair compute the answer lengths
and run the constraint processor on every readable substring pair.

\subsection{A neighborhood of checks}

Introduce a generator $J$ and one generator $X_{x,i}$ per answer bit.
Use disjoint generator lists for different questions and put
$\mathcal D_x=\{J\}\cup\{X_{x,i}:1\le i\le\ell_x\}$ and
$k_0=1+\max_x\ell_x$. At a point $q$ impose the following checks.
\begin{enumerate}
\item Require $Jq\ne q$, and for all $x$ and $A,B\in\mathcal D_x$
require $A^2q=q$ and $ABq=BAq$.
\item Each readable generator $X$ must satisfy $Xq=q$ or $Xq=Jq$.
Read these as zero and one, respectively.
\item For every positive-weight pair $xy$ and every equation selected
by the readable bits at $q$, require
\[
                 J^c X^\alpha Y^\beta q=q ,
\]
where $X^\alpha$ and $Y^\beta$ denote the products of the indicated
generators for $x$ and $y$ in a fixed order.
\end{enumerate}
At the chosen root $p$ impose all these checks at $q=up$ for
every positive word $u$ of length at most $2k_0$, including the empty
word. Each equality $Aq=Bq$ asks whether $u^{-1}B^{-1}Au$ fixes
$p$. The entire conjunction is thus a finite Boolean function of
fixed-point queries.

\subsection{A trace identity}

Suppose first that the first two checks hold globally on $2m$ points.
The involution $J$ partitions the set into pairs. On the antisymmetric
subspace of the corresponding permutation representation, $J$ acts
as $-I$ and the other generators act by signed permutation matrices.
Write $e_j$ for the normalized difference of the two basis vectors in
pair $j$. A word fixes either point in that pair exactly when its
matrix sends $e_j$ to $e_j$. Readable generators are diagonal.
Conversely every signed permutation matrix lifts to a permutation of
the $2m$ signed points commuting with the sign flip.

For questions $x,y$ write $P_a,Q_b$ for the two joint spectral
measurements. Denote by $R_r,S_s$ the sums of the respective
projections having the indicated readable substrings. Both are diagonal.
Let $\Pi$ be a diagonal projection commuting with the generators of
question $y$. Then
\[
              \nu_\Pi(a,b)=\operatorname{tr}_m(P_aQ_b\Pi)
\]
is a nonnegative subdistribution of the answer law with total mass
$\operatorname{tr}_m(\Pi)$. Indeed $Q_b\Pi$ and $Q_b(I-\Pi)$
are projections summing to $Q_b$. For one equation triggered by $r,s$,
summing the violation indicator against this subdistribution gives
\[
\begin{aligned}
 \sum_{\substack{a,b:\,\mathrm{read}(a)=r,\ \mathrm{read}(b)=s\\
                c+\alpha\cdot a+\beta\cdot b=1}}\nu_\Pi(a,b)
  &=\tfrac12\operatorname{tr}_m\!\left[
       R_r\big(I-(-1)^cX^\alpha Y^\beta\big)S_s\Pi\right]\\
  &=\frac1{2m}\!\!\sum_{\substack{j:\ R_re_j=S_se_j=\Pi e_j=e_j}}
       \left(1-\langle e_j,(-1)^c X^\alpha Y^\beta e_j\rangle\right).
\end{aligned}
\]
The first equality follows by expanding the parity indicator. In the
product, the $x$ operators remain on the left and the $y$ operators
on the right. Each term in the last sum is nonnegative.

Lift a perfect signed-permutation strategy to the signed points and
take $\Pi=I$. Every violation probability is zero. Each triggered
diagonal entry in the last sum must therefore be one, so the third
check passes at every point. This proves completeness.

\subsection{Soundness on arbitrary finite actions}

Let $G$ be the set of passing roots of an arbitrary action on
$\Omega$. Take two disjoint copies if necessary to make $|\Omega|=2m$.
This preserves $|G|/|\Omega|$. We construct one synchronous strategy
whose success probability on each positive-weight question pair is
at least this fraction.

First fix $p\in G$ and $q=vp$ for a positive word $v$ of length at
most $k_0$. The orbit of $q$ under $\mathcal D_x$ consists of images
of words using each generator at most once in a fixed order.
To see this, prepend a generator to an ordered word, then sort adjacent
letters and delete squares. The starting length is at most
$|\mathcal D_x|+1$, so the suffix to the right of any rewritten pair
has length at most $k_0-1$. Every rewrite is justified by the first
check in the tested neighborhood of $p$. The set of ordered-word
images is closed under each generator, hence also under its inverse
by finiteness. The orbit lies in the tested neighborhood, and all
three checks hold at every point of it.

Let $\Omega_y$ be the union of the original $\mathcal D_y$-orbits
of passing roots, and put $B=\bigcup_y\Omega_y$. Let $A_x$ be the
union of the original $\mathcal D_x$-orbits of points of $B$.
Every point of $B$ is within $k_0$ positive steps of a passing root,
so the preceding argument applies to every $A_x$. Keep $J$ on
$\bigcup_x A_x$ and extend it by pairing the remaining points, whose
number is even. For each question $x$ keep its generators on $A_x$
and use the identity outside $A_x$. The new permutations satisfy the
first two checks everywhere, since $J$ preserves each $A_x$ and its
complement.

For a positive-weight question pair $xy$, the set $\Omega_y$ is
invariant under the new $J$ and the new generators of $y$. On this
set all readable values agree with their original values. In the
constraint word $J^c X^\alpha Y^\beta$, the rightmost product
$Y^\beta$ stays inside $\Omega_y\subseteq A_x$, and the remaining
operations stay inside $A_x$. The whole word thus agrees with its old
action and fixes the point. Let $\Pi_y$ select the pairs in $\Omega_y$.
It commutes with the generators of $y$, so the trace identity shows
that every triggered equation has violation mass zero under
$\nu_{\Pi_y}$. On a repeated question the spectral measurements
already agree. The success probability of this strategy on $xy$ is
therefore at least
\[
 \operatorname{tr}_m(\Pi_y)=\frac{|\Omega_y|}{|\Omega|}
                       \ge\frac{|G|}{|\Omega|}.
\]
The projection selects a subdistribution for the analysis of the
fixed strategy. Averaging over question pairs and using the value bound
in the nonhalting case gives $|G|/|\Omega|\le1/2$. This proves
Proposition~\ref{prop:hard}.\hfill$\square$

\section*{Formalization and note on preparation}

\point{Lean~4 formalization}
A companion Lean~4 formalization of the main results, pinned to
toolchain \nolinkurl{leanprover/lean4:v4.36.0-rc2}, is available at
\url{https://github.com/CAIMEOX/QuantumCapacity.git}.
It covers Theorem~\ref{thm:main} (both for algebraic Choi matrices and
for positive definite Choi matrices over $\mathbb Q(\mathrm i)$ at fixed
error $\epsilon=1$), Corollaries~\ref{cor:cut} and~\ref{cor:cutoff},
and the unassisted quantum coding theorem~\eqref{eq:capacity}, building
on pinned upstream formalizations of tailored $\mathrm{MIP}^*=\mathrm{RE}$
subgroup tests and finite-dimensional quantum information primitives.
The build checks that all project theorems and imported targets depend
only on Lean's standard axioms (\texttt{propext},
\texttt{Classical.choice}, and \texttt{Quot.sound}), and includes an
empty-environment kernel replay script (\texttt{replay.lean}).

\point{Use of large language models and revision status}
Large language models (LLMs) were used to assist in completing parts of
the proof, organizing several lemmas, and producing portions of the
Lean~4 code. The resulting lemmas, proof steps, and code have undergone
an initial human review, alongside machine verification of the
formalized statements in Lean~4. We plan to reorganize and polish both
the exposition and the formalization into a cleaner, more readable
version in a future revision.

\clearpage
\begingroup
\small
\interlinepenalty=10000
\bibliographystyle{unsrt}
\bibliography{references}
\endgroup
\end{document}